\documentclass[apj]{emulateapj}

\usepackage{color}
\usepackage{CJKutf8}
\usepackage{subfigure}
\usepackage[colorlinks=true,citecolor=blue,linkcolor=blue]{hyperref}
\usepackage{amsmath}
\usepackage{longtable}
\usepackage[normalem]{ulem} 

\expandafter\def\csname 0509 \endcsname{SNR 0509$-$67.5}
\expandafter\def\csname 0519 \endcsname{SNR 0519$-$69.0}
\expandafter\def\csname n103b \endcsname{N103B}
\expandafter\def\csname deml71 \endcsname{DEM L71}
\expandafter\def\csname 0548 \endcsname{SNR 0548$-$70.4}
\expandafter\def\csname 0509_ \endcsname{0509$-$67.5}
\expandafter\def\csname 0519_ \endcsname{0519$-$69.0}
\expandafter\def\csname 0548_ \endcsname{0548$-$70.4}
\newcommand {\snr}[1]{\csname #1 \endcsname}

\newcommand {\ha}{H$\alpha$}
\newcommand {\sii}{[\ion{S}{2}]}

\begin{document}
\begin{CJK}{UTF8}{bsmi}



\title{Assessing a Possible Surviving Companion in the Type Ia SNR DEM L71}


\author{Wing-Ying Eaudrie Wan (尹穎盈)\altaffilmark{1}, Chuan-Jui Li (李傳睿)\altaffilmark{*1}, Yu-Kai Lin (林昱愷)\altaffilmark{1}, \\ Kuo-Chuan Pan (潘國全)\altaffilmark{2}}
 
\affil{$^1$ Graduate Institute of Applied Physics, National Chengchi University, Taipei 116026, Taiwan\ 
\\*cjli@nccu.edu.tw\\
$^2$ Department of Physics and Institute of Astronomy, National Tsing Hua University, Hsinchu 30013, Taiwan
}

\altaffiltext{1}{Corresponding authors: Wing-Ying Eaudrie Wan, Chuan-Jui Li}


%

\begin{abstract}
To reveal the nature of Type Ia supernovae, one approach is to
identify surviving companions of the progenitor systems near the explosion centers of their remnants. In DEM\,L71, Star\,80 was previously reported as a potential surviving companion because of its peculiar radial velocity, offset by more than 2.5$\sigma$ from the mean of the underlying stellar population. However, this star lies at a relatively large distance (13.2\arcsec)
from the previously estimated SN explosion site, whose positional uncertainty was not well quantified. If it were the surviving companion, it would require an unusually large proper motion. In this study, we apply a robust mixture-model framework to reassess the explosion site and determine a positional uncertainty of $8\farcs85$ at the 68.3\% confidence level. Consequently, we define a primary search radius of $13\farcs95$. Star\,80 lies only $0\farcs52$ beyond this radius, greatly reducing the required proper motion. Furthermore, the photometric properties of Star\,80 lie close to post-He-flash red giant surviving-companion models in the color--magnitude diagrams. 
Its stellar properties are broadly consistent with a post-He-flash red giant, and its Gaia DR4 LMC membership probability of 99.92\% supports its possible association with DEM L71.
These results suggest that Star\,80 is a plausible surviving-companion candidate for the SN progenitor in DEM\,L71.
Finally, we estimate the circumstellar medium mass within the remnant to be $\sim$0.10--0.49\,$M_\odot$. The presence of circumstellar medium is compatible with either a single-degenerate or core-degenerate scenario, while its aspherical structure is consistent with the latter.

\end{abstract}


\section{\bf Introduction}  \label{sec:introduction}

Type Ia supernovae (SNe Ia) play a fundamental role as standardizable candles for measuring cosmological distances and probing the accelerating expansion of the Universe \citep{Riess1998, Perlmutter1999}. The nature of SN Ia progenitors remains under debate (see \citealt{Ruiter2025} for a review). Two classical progenitor channels are generally considered: the single-degenerate (SD; \citealt{Whelan1973, Nomoto1982}) and double-degenerate (DD; \citealt{Iben1984, Webbink1984}) scenarios. In the SD scenario, a carbon–oxygen (CO) white dwarf accretes material from a non-degenerate companion via Roche lobe overflow, approaching the Chandrasekhar mass. In the DD scenario, two CO white dwarfs lose orbital energy through gravitational-wave radiation, leading to orbital decay and eventual merger. This merger can bring the system to the critical mass required for a thermonuclear explosion as an SN Ia (see \citealt{Wang2012, Maoz2014, Wang2018, RuizLapuente2019} for a review).

In the DD scenario, no detectable companion is expected after the SN explosion. In contrast, in the SD scenario, simulations of the interaction between the SN ejecta and the companion show that this companion can survive the SN explosion. Furthermore, its post-impact evolution suggests that it should remain detectable for an extended period \citep{Marietta2000, Pan2014, Wang2025, Pan2026}. Thus, the identification of a surviving companion near the center of a Type Ia supernova remnant (SNR Ia) would support an SD origin \citep{RuizLapuente1997, Canal2001}. Dense circumstellar medium (CSM) can also provide important constraints on the progenitor system.

In theoretical models, the nondegenerate companion can be a main-sequence (MS) star \citep{Ivanova2004, Wang2010}, a red giant (RG; \citealt{Hachisu1999, Hachisu2008}), an asymptotic giant branch (AGB) star \citep{Chiotellis2012, Burkey2013}, or a helium star \citep{Bildsten2007, Wang2009b}. After the SN explosion, these companions can survive and exhibit distinct photometric properties. Therefore, they may be identified by comparing their locations in color–magnitude diagrams (CMDs) with theoretical post-impact evolutionary tracks \citep{Pan2014, Marietta2000, Pan2026}. Surviving companions may also be identified through their spectroscopic signatures, such as peculiar kinematics or metallicities \citep{RuizLapuente2004, Gonzalez2009, Gonzalez2012, Kerzendorf2013}. 

Extensive searches for surviving companions of Type Ia SN progenitors have been conducted in Galactic Type Ia SNRs, including Tycho \citep{RuizLapuente2004, Fuhrmann2005, Ihara2007, Gonzalez2009, Kerzendorf2009, Lu2011, Kerzendorf2013, Bedin2014, Xue2015, Kerzendorf2018a, RuizLapuente2019}, SN 1006 \citep{Gonzalez2012, Kerzendorf2012, Kerzendorf2018b}, Kepler \citep{Kerzendorf2013, RuizLapuente2018b, Lin2026}, and G272.2–3.2 \citep{RuizLapuente2023, Pan2026}. However, no surviving companion has been unambiguously identified near the explosion centers of these remnants (see \citealt{RuizLapuente2019} for a review). In addition, studies in our Galaxy are often limited by high interstellar extinction, crowded fields, and uncertain distances to the remnants.

The absence of any identified surviving companion suggests that the classical SD and DD channels may be overly simplified. To account for these observational discrepancies, several alternative models have been proposed, including the sub-Chandrasekhar mass model \citep{Nomoto1982, Woosley1986, Bildsten2007, Shen2009, Pakmor2013, Shen2018a, Shen2018b}, the super-Chandrasekhar mass model \citep{Yoon2004, Hachisu2012a, Hachisu2012b, Wang2014}, the single-star model \citep{Iben1983, Tout2008}, the violent double-degenerate merger model \citep{Pakmor2010}, the collisional double-degenerate model \citep{Kushnir2013}, the spin-up/spin-down scenario \citep{DiStefano2011, Justham2011}, the core-degenerate (CD) model \citep{Tsebrenko2013, Kashi2011, Soker2014}, and the M-dwarf model \citep{Wheeler2012, Pan2026}. In particular, CSM can also be produced in the CD scenario through common-envelope ejection and interactions with jets \citep{Kashi2011, Tsebrenko2013, Soker2014}. The non-detection of surviving companions might favor low-mass companions, short binary separations, or SN explosion energies different from standard SD models \citep{Rau2022}.

To extend this study, the Large Magellanic Cloud (LMC) provides an ideal laboratory for searches for surviving companions of SN progenitors, given its well-constrained distance ($\sim$50 kpc; \citealt{Pietrzynski2019}) and low interstellar extinction \citep{Zaritsky2004}. Previous searches have focused on five young Type Ia SNRs exhibiting Balmer-dominated shocks: 0509–67.5, 0519–69.0, N103B (0509–68.7), DEM L71 (0505–67.9), and 0548–70.4 \citep{Schaefer2012, Edwards2012, Pagnotta2015, Hovey2016, Litke2017, Li2019}. In SNR 0509–67.5, no stars have been identified near its geometric center, ruling out an SD origin for this remnant \citep{Schaefer2012, Litke2017}. In contrast, potential surviving companion candidates have been proposed through photometric or spectroscopic studies in three other remnants: 0519$–$69.0, N103B, and DEM L71 \citep{Li2017, Li2019}. 
In addition, dense CSM has been detected in four of the five Type Ia SNRs: 0519–69.0, N103B, DEM L71, and 0548–70.4 \citep{Williams2014, Li2017, Li2021, Guest2022, Williams2022, Guest2023}. Variations in the physical properties of the dense CSM appear to reflect an evolutionary effect \citep{Li2021}. This suggests that SN Ia progenitor systems in the LMC may differ from those in the Milky Way.

\begin{figure}[]
    \includegraphics[width=0.5\textwidth]{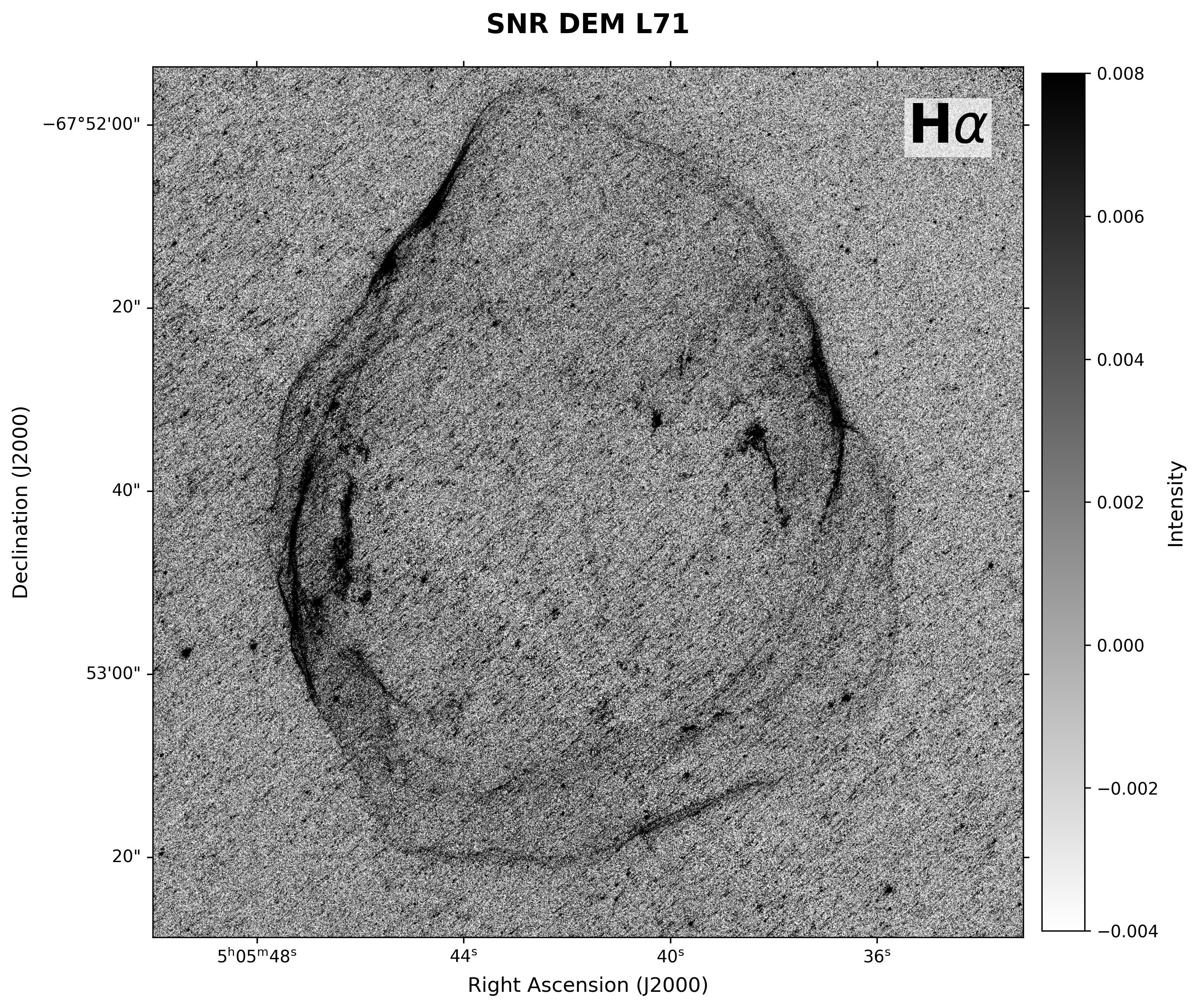}
    \caption{ HST \ha\ images of \snr{deml71}. The image has been smoothed for display and is shown in units of electrons s$^{-1}$ pixel$^{-1}$.}
    \label{ds9_DEM_L71_plot}
\end{figure}

Among these SNRs, DEM L71 is of particular interest because the proposed surviving companion candidate, Star 80, has a relatively high signal-to-noise spectrum from the VLT MUSE observations \citep{Li2019}, providing more reliable inferred stellar properties compared to the candidates in other remnants. We therefore focus on DEM L71 in this study. DEM L71 has an estimated age of $4360 \pm 290$ yr based on its size and shock velocity \citep{Ghavamian2003}. \citet{Pagnotta2015} used \textit{Chandra} X-ray data \citep{Hughes2003, Rakowski2003} and Gemini/GMOS H$\alpha$ imaging to derive a geometric center, finding no confirmed surviving companion near this location. Alternatively, \citet{Li2019} fitted the Balmer-dominated shocks with an ellipse and adopted its center as the explosion site. The Balmer-dominated shell of DEM L71 is shown in the \textit{HST} H$\alpha$ image in Figure \ref{ds9_DEM_L71_plot}. Within this framework, they identified a potential candidate, Star 80, primarily based on its peculiar radial velocity relative to the underlying stellar population. However, Star 80 lies at a relatively large offset from the adopted explosion center. Because the positional uncertainty of the explosion site was not rigorously quantified, associating Star 80 with the SN would require an unusually high proper motion \citep{Li2019}.

To address the uncertainty in the explosion site, we first apply a mixture-model framework to determine a revised explosion site and quantify its positional uncertainty \citep{Li2026}. We then assess whether the location of Star 80 is consistent with expectations for a surviving companion of this SN's progenitor. Using high-resolution Hubble Space Telescope (HST) photometry, we examine the stellar population near the revised explosion site. By comparing the HST observations with companion models within symbiotic channels for SN Ia progenitors, including RG, AGB, thermally pulsing AGB (TP-AGB), and post-He-flash RG companions \citep{Hachisu1996, Hachisu1999, Wang2025}, we investigate the nature of the candidate surviving companion, Star 80, in DEM L71. In addition, we estimate the mass of the dense CSM in DEM L71, placing further constraints on the SN progenitor system.

This paper is organized as follows. Section 2 describes the observations. Section 3 presents the revised explosion center and its positional uncertainty derived from our  mixture-model framework. Section 4 reports a photometric search for surviving companions near the revised explosion center. Section 5 estimates the mass of the CSM in DEM L71. Section 6 discusses the results and their implications for the SN progenitor system. Section 7 summarizes our results.

\section{\bf Observations} \label{sec:observations}  

\subsection{\textit{HST} Observations} \label{subsec:hst}

The \textit{HST} H$\alpha$ images of DEM L71 were obtained in Program
13282 (PI: You-Hua Chu) on 2014 March 5, using the UVIS channel of the
Wide Field Camera 3 (WFC3) and the F656N filter. The WFC3/UVIS field of
view is $162^{\prime\prime} \times 162^{\prime\prime}$, and the drizzled
images have a pixel scale of $\sim0\farcs04$. The observations were
dithered using the WFC3-UVIS-GAP-LINE pattern with three points and a
point spacing of $2\farcs414$. The total exposure time was 1350 s. The
FLASH = 11 option was used for the F656N observations to mitigate charge
transfer efficiency (CTE) degradation in WFC3.

We also use \textit{HST} F475W, F555W, and F814W images obtained in the
same program for stellar photometry. The F475W and F555W observations
were obtained on 2014 March 4, with total exposure times of 1050 and
1117 s, respectively, while the F814W observations were obtained on
2014 March 5 with a total exposure time of 1050 s. The FLASH = 5 and 4
options were used for the F475W and F814W observations, respectively,
to mitigate CTE degradation.

Point-spread-function photometry was performed with DOLPHOT
\citep{Dolphin2000}, following the procedures described in
\citet{Li2019}. The resulting photometry is used to construct
CMDs and search for possible surviving companions of the SN progenitor.

\subsection{VLT MUSE Observations} \label{subsec:muse}

We use archival observations of DEM L71 obtained with the Multi Unit
Spectroscopic Explorer (MUSE) on the ESO Very Large Telescope (VLT)
UT4 on 2015 November 16 under Program 096.D-0352(A) (PI: Leibundgut).
The observations were obtained in the wide-field mode, providing a
$60^{\prime\prime} \times 60^{\prime\prime}$ field of view with a
spatial sampling of $0\farcs2$ spaxel$^{-1}$. The total exposure time
was 900 s.

The MUSE data cover the wavelength range 4750--9350 \AA\ with a
spectral sampling of 1.25 \AA\ pixel$^{-1}$. This range includes
prominent nebular emission lines such as H$\alpha$, H$\beta$,
[\ion{O}{3}] $\lambda\lambda4959,5007$,
[\ion{N}{2}] $\lambda\lambda6548,6583$, and
[\ion{S}{2}] $\lambda\lambda6716,6731$. The data reduction followed
the procedures described in \citet{Li2019}, using the standard MUSE
data reduction pipeline \citep{Weilbacher2014}. 

In this work, we use the stellar spectroscopic results of \citet{Li2019} 
to further investigate the nature of Star 80. 
We also use the VLT MUSE observations of the nebular knots to estimate 
the CSM mass in DEM L71.

\subsection{Gaia DR4 Data} \label{subsec:gaia}

We obtain astrometric parameters of candidate stars from the Gaia Data Release 4 (DR4) main source catalog and their LMC membership probabilities and stellar parameters from the \texttt{lmc\_smc\_members} table. 
Gaia DR4 uses 66 months of observations to provide source positions, parallaxes ($\varpi$), proper motions ($\mu_{\alpha*}$ and $\mu_{\delta}$), and broad-band $G$ photometry for more than a billion sources \citep{Hernandez2026}.

The LMC membership probability, provided as
\texttt{probability\_lmc} in the Gaia DR4 archive,
is defined as the "probability that star is a member of LMC."%
\begingroup
\interfootnotelinepenalty=10000\relax
\footnote{\url{https://gea.esac.esa.int/archive/documentation/GDR4/Gaia_archive/chap_datamodel/sec_dm_performance_verification/ssec_dm_lmc_smc_members.html}}%
\endgroup\space
This probability corresponds to the membership score returned
by a neural network classifier \citep{Gaia2026LMC}. The neural network classifier takes
into account 11 astrometric and photometric observables:
stellar positions, parallaxes and their uncertainties,
proper motions and their uncertainties, and Gaia
$G$, $G_{\rm BP}$, and $G_{\rm RP}$ magnitudes.
For stars classified as LMC members, stellar parameters
such as effective temperature, surface gravity, metallicity,
stellar mass, and stellar radius are inferred using dedicated
GSP-Phot processing with a distance prior centered on
49.6 kpc \citep{Gaia2026LMC}.

\section{\bf Site of SN Explosion and Search Radii} \label{sec:}  

To search for a surviving companion of the SN progenitor in an SNR, we first determine the SN explosion site and identify possible surviving companion candidates in its vicinity. In a previous study, \citet{Pagnotta2015} derived the explosion center of DEM L71 using four different gas regions identified in X-ray images. However, an SNR can exhibit different structures at different wavelengths \citep{Ou2018}, leading to different inferred explosion centers and, consequently, different surviving companion candidates \citep{Lin2026}. Therefore, we use the H$\alpha$ image, specifically the Balmer-dominated shocks, as an independent probe to determine the SN explosion center. The Balmer-dominated shocks are characteristic of collisionless shocks propagating into the partially neutral ambient interstellar medium (ISM; \citealt{Chevalier1980}) and therefore trace the curvature of the forward shock front \citep{Li2017, Litke2017, Li2019, Li2026, Lin2026}.

\begin{figure*}[]
    \includegraphics[width=0.5\textwidth]{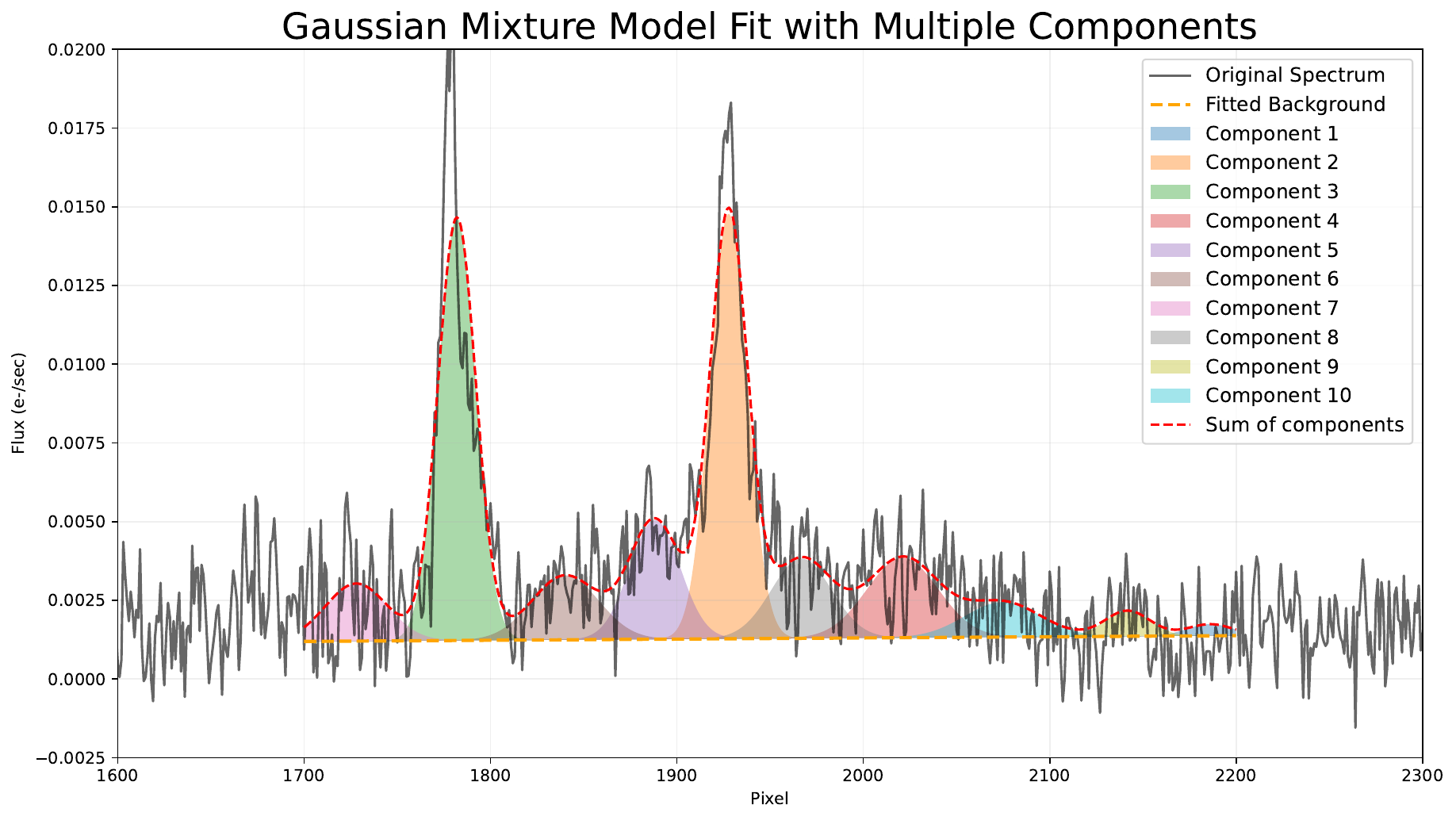}
    \includegraphics[width=0.5\textwidth]{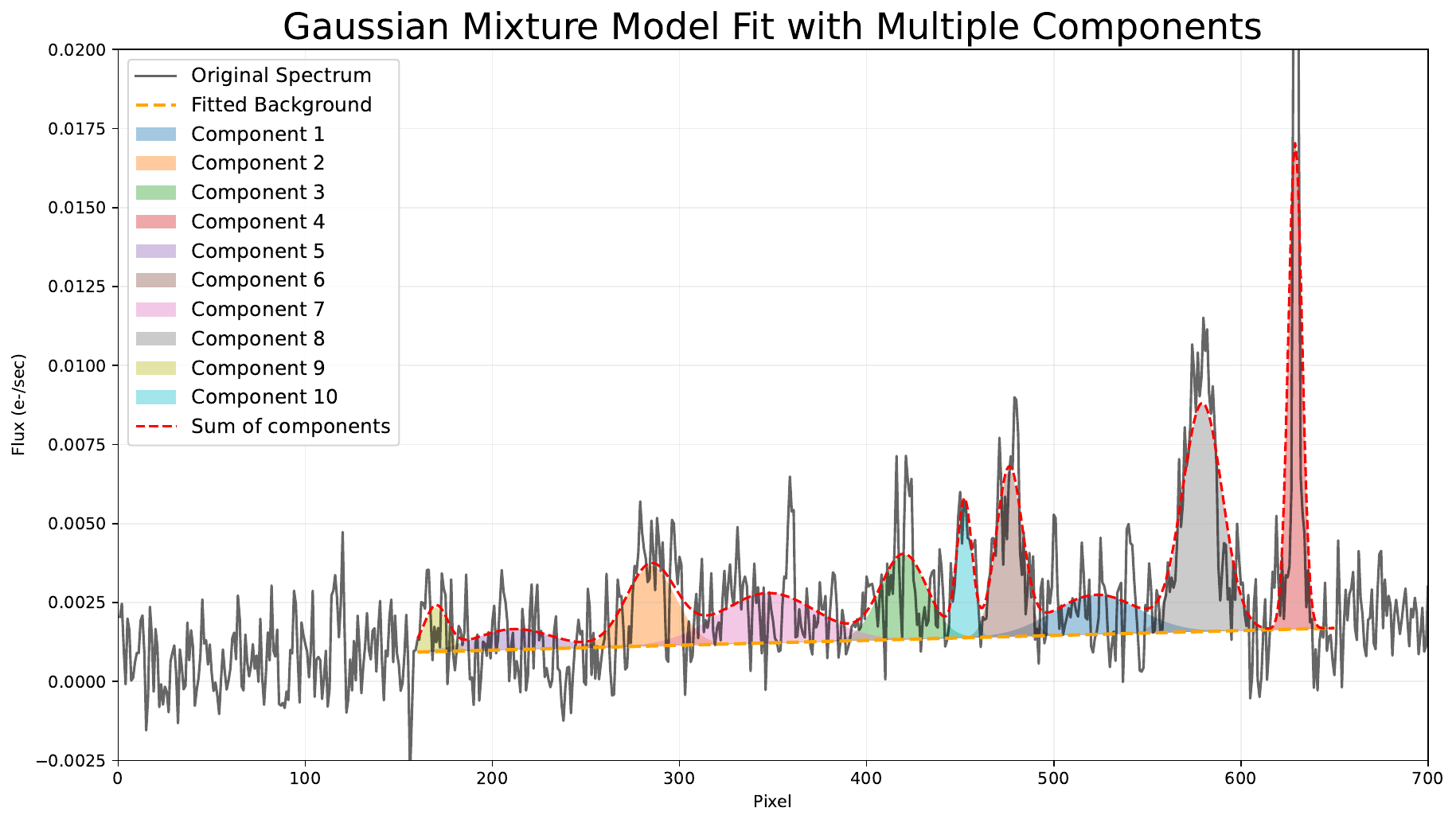}
    \caption{ Left: A high S/N example of an HST H$\alpha$ profile of DEM L71 with its GMM fit at a position angle of 180$^\circ$. Component 2 (orange) traces the shock front, while Component 3 (green) is associated with nebular knots. Right: The corresponding profile on the opposite side at the same position angle, shown as a low-S/N example. Component 2 (orange) traces the shock front, Component 4 (red), the strongest component, corresponds to a star, and Component 8 (gray) is associated with nebular knots. }
    \label{180R}
\end{figure*}

In this study, we follow the robust mixture-model framework developed by \citet{Li2026} to reassess the SN explosion site of DEM L71 and quantify its positional uncertainty. The detailed methodology is presented in \citet{Li2026}. From the HST H$\alpha$ image, we extract surface-brightness profiles of DEM L71 at successive position angles around the remnant, as shown in Figure \ref{180R}.
We first apply a Gaussian Mixture Model (GMM; \citealt{McLachlan2000}) to each observed H$\alpha$ profile. The GMM fitting performs an unsupervised machine-learning-based decomposition of the H$\alpha$ brightness distributions into multiple Gaussian components. The resulting Gaussian components characterize the shock structures, nebular knots, or stellar objects (Figure \ref{180R}).
We then identify the physical structure corresponding to each fitted component by comparing its location with the H$\alpha$ emission features in the HST image. The components associated with the Balmer-dominated filaments are then used to reconstruct the spatial distribution of shocks. By tracing the Balmer-dominated shock fronts, we define the boundary of the Balmer shell and determine the SN explosion site.

\begin{figure}[]
    \includegraphics[width=0.5\textwidth]{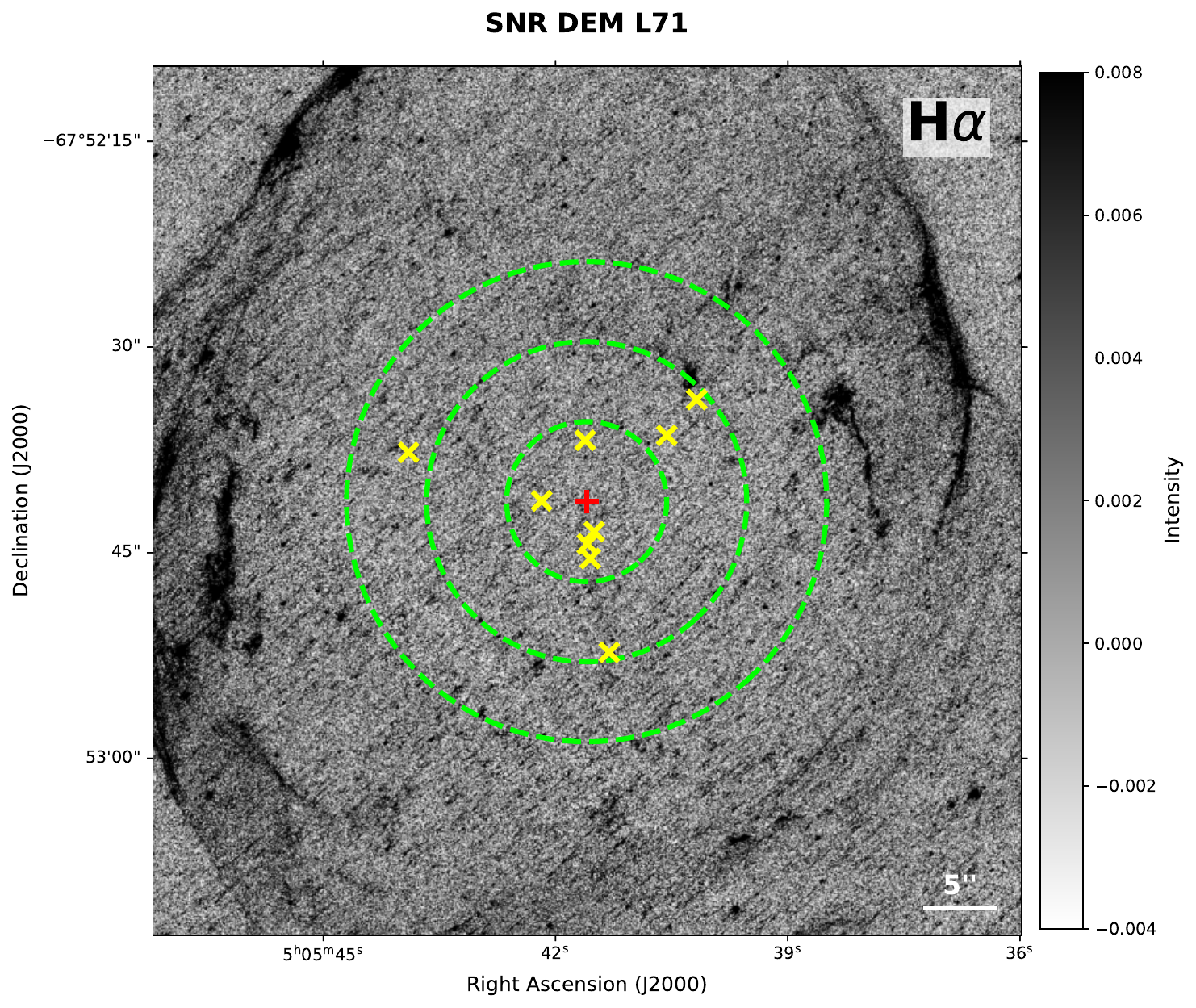}
    \caption{  
    HST H$\alpha$ image of DEM L71. The yellow X symbols mark the explosion centers derived from the individual position-angle measurements, while the red cross indicates the revised explosion center obtained from their mean position. The revised explosion center is at
R.A. = 05:05:41.5972 and Decl. = $-67$:52:41.258 (J2000). The green circles denote the 1$\sigma$, 2$\sigma$, and 3$\sigma$ positional uncertainties of the revised explosion center, where 1$\sigma \simeq 5\farcs84$.}
    \label{DEM_L71_3sigma_center}
\end{figure}

\begin{figure}[]
    \includegraphics[width=0.5\textwidth]{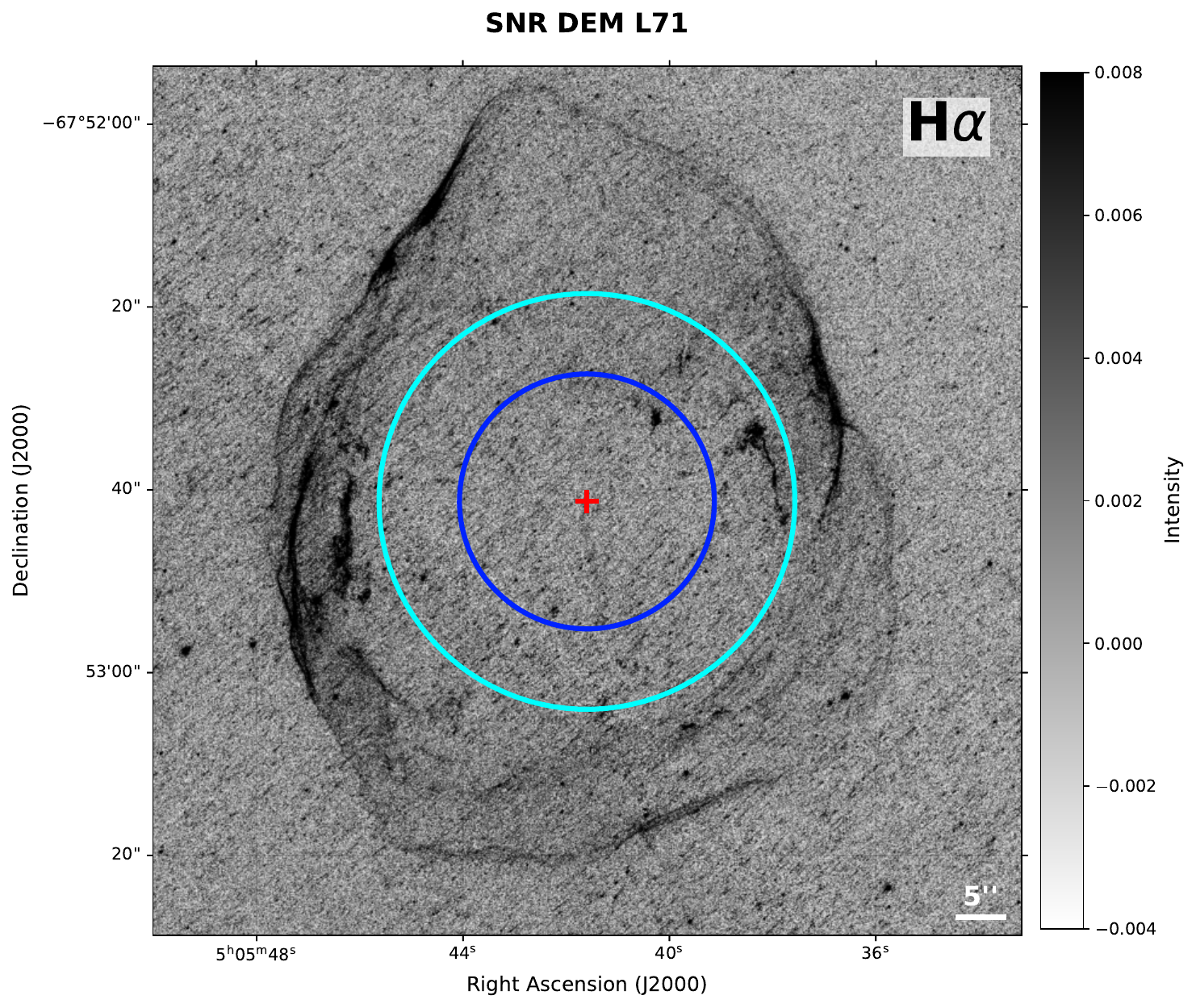}
    \caption{HST H$\alpha$ image of DEM L71 overplotted with the
revised explosion center and the search regions for a surviving
companion. The red cross marks the revised explosion center at
R.A. = 05:05:41.5972 and Decl. = $-67$:52:41.258 (J2000).
The blue and cyan circles indicate the primary ($13\farcs95$) and
secondary ($22\farcs75$) search radii for MS and helium-star
companions, respectively. Both search radii include the 68.3\%
positional-confidence radius ($1.515\sigma$ for a
two-dimensional Gaussian distribution) of the revised explosion
center. An RG companion is expected to have a smaller search radius
than the primary MS search radius.}
    \label{DEM_L71_searchradius}
\end{figure}

\subsection{Gaussian Mixture Models Fitting}

The GMM is applied independently to the H$\alpha$ surface-brightness profile of DEM L71 at each position angle around the remnant. Each profile is first converted into an intensity-weighted probability distribution. Positions are then randomly sampled from this distribution, such that brighter locations are sampled more frequently than fainter ones. Thus, the input to the GMM is not the surface brightness itself, but a set of positions sampled according to the observed brightness distribution. 

These sampled positions are modeled using a one-dimensional GMM \citep{McLachlan2000},
\begin{equation}
p(s)
=
\sum_{k=1}^{K}
\pi_k
\mathcal{N}
\left(
s \mid \mu_k,\sigma_k^2
\right),
\end{equation}
where $s$ denotes the sampled position along the surface-brightness profile, $K$ is the number of Gaussian components, $\pi_k$ is the mixing coefficient (i.e., the relative weight of the $k$th Gaussian component), and $\mu_k$ and $\sigma_k$ are the mean position and standard deviation of the $k$th component, respectively. The
Gaussian probability density is defined as
\begin{equation}
\mathcal{N}
\left(
s \mid \mu_k,\sigma_k^2
\right)
=
\frac{1}{\sqrt{2\pi\sigma_k^2}}
\exp
\left[
-\frac{(s-\mu_k)^2}{2\sigma_k^2}
\right].
\label{eq:gaussian}
\end{equation}
The mixing coefficients satisfy
$\pi_k \geq 0$ and $\sum_{k=1}^{K}\pi_k=1$.

The GMM represents the overall distribution as the sum of $K$ Gaussian components. Different components may describe distinct brightness features associated with diffuse interior emission, nebular knots, stellar objects, Balmer-dominated filaments, or other shock features. The model parameters are determined by maximizing the log-likelihood,
\begin{equation}
\ln \mathcal{L}
=
\sum_{i=1}^{N}
\ln
\left[
\sum_{k=1}^{K}
\pi_k
\mathcal{N}
\left(
s_i
\mid
\mu_k,\sigma_k^2
\right)
\right],
\end{equation}
where $N$ is the number of sampled positions. The log-likelihood quantifies how well a given set of Gaussian components describes the sampled positions. The optimization is performed using the expectation--maximization (EM) algorithm implemented in the \texttt{GaussianMixture} class of \texttt{scikit-learn}. The EM algorithm iteratively updates the positions, widths, and relative weights of the Gaussian components until the log-likelihood converges.

Increasing the number of Gaussian components generally improves the fit, but an excessively complex model may reproduce noise rather than physically meaningful emission structures. We therefore fit models with different numbers of Gaussian components and select the preferred model using the Bayesian information criterion (BIC),
\begin{equation}
\mathrm{BIC}
=
k_{\mathrm{par}}\ln N
-
2\ln\hat{\mathcal{L}},
\end{equation}
where $k_{\mathrm{par}}$ is the number of free model parameters and $\hat{\mathcal{L}}$ is the maximum likelihood of the fitted model. The term $-2\ln\hat{\mathcal{L}}$ measures the goodness of fit, with a larger maximum likelihood giving a smaller value, whereas $k_{\rm par}\ln N$
penalizes model complexity by increasing with the number of free
parameters. The BIC therefore balances goodness of fit against model complexity: models with too few components may inadequately describe the observed profile, whereas models with too many components may overfit the data. The model with the lowest BIC is therefore adopted as the final model. 

Because the GMM fitting is performed independently for each position angle, the preferred number of Gaussian components may vary from one position angle to another, and thus across the remnant. Once the preferred number of Gaussian components has been determined for each position angle, the fitted components are cross-checked against the HST H$\alpha$ features. Components associated with diffuse interior emission, nebular knots, stellar objects, and other unrelated features are excluded, leaving only those corresponding to the Balmer-dominated filaments (Figure \ref{180R}). The spatial locations of these components are then combined to reconstruct the Balmer-dominated shell and define the SNR boundary.

\subsection{Center Determination and Search Radii}

The SN explosion center and its positional uncertainty are determined from the boundaries of the Balmer-dominated shell identified at successive position angles. At each position angle, we identify the two opposing shell boundaries and adopt their midpoint as an estimate of the center along that direction. Combining the center estimates from all position angles gives a distribution of center positions (Figure \ref{DEM_L71_3sigma_center}). We adopt the mean of this distribution as the final SN explosion center and the standard deviations in R.A. and decl. as the corresponding positional uncertainties.  The resulting explosion center is located at R.A. $=$ 05:05:41.5972 and decl. $=$ -67:52:41.258 (J2000), with positional uncertainties of $\sigma_{\mathrm{R.A.}}=$ 5\farcs93 and $\sigma_{\mathrm{decl.}}=$ 5\farcs75, where the R.A. uncertainty has
been projected onto the sky by including the $\cos\delta$ correction.

To define the search regions for a possible surviving companion of the SN progenitor, we estimate the maximum distances that different types of companions could have traveled since the SN explosion. Based on the predicted post-explosion velocities of surviving companions, we construct primary and secondary search regions using transverse velocities of up to 270 and 730 km s$^{-1}$ for surviving MS and helium-star companions, respectively \citep{Pan2010, Pan2012a, Pan2012b, Pan2013, Pan2014}. At the distance and age of DEM L71, adopting an age of 4500 yr for convenience, these velocities correspond to angular displacements of 5\farcs1 and 13\farcs9, respectively. 

For surviving RG companions, earlier models predicted a runaway velocity of $\lesssim50$ km s$^{-1}$ \citep{Pan2012a} and a kick velocity of $\lesssim30$ km s$^{-1}$ \citep{Pan2014}. More recent
calculations predict a final orbital velocity of $79$ km s$^{-1}$ \citep{Wang2025}. Combining this orbital velocity with the predicted kick velocity gives a conservative upper limit of $\sim109$ km
s$^{-1}$ for the post-impact velocity. Although this value is higher
than previous estimates, it remains much smaller than those predicted
for surviving MS and helium-star companions. The corresponding RG search radius therefore lies within the primary search region.

\begin{figure*}[ht]
    \centering
    \includegraphics[width=0.49\linewidth]{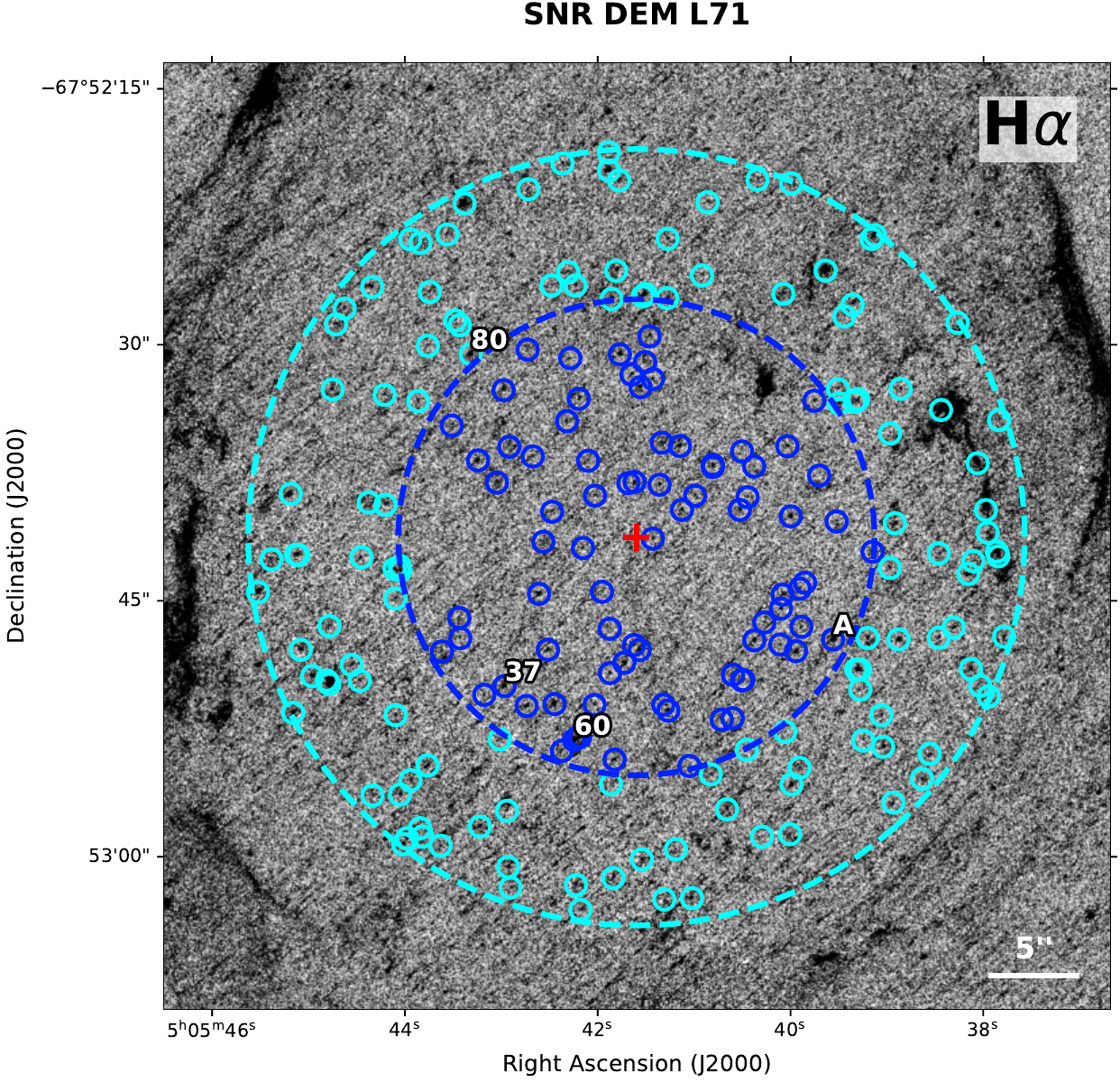}
    \includegraphics[width=0.49\linewidth]{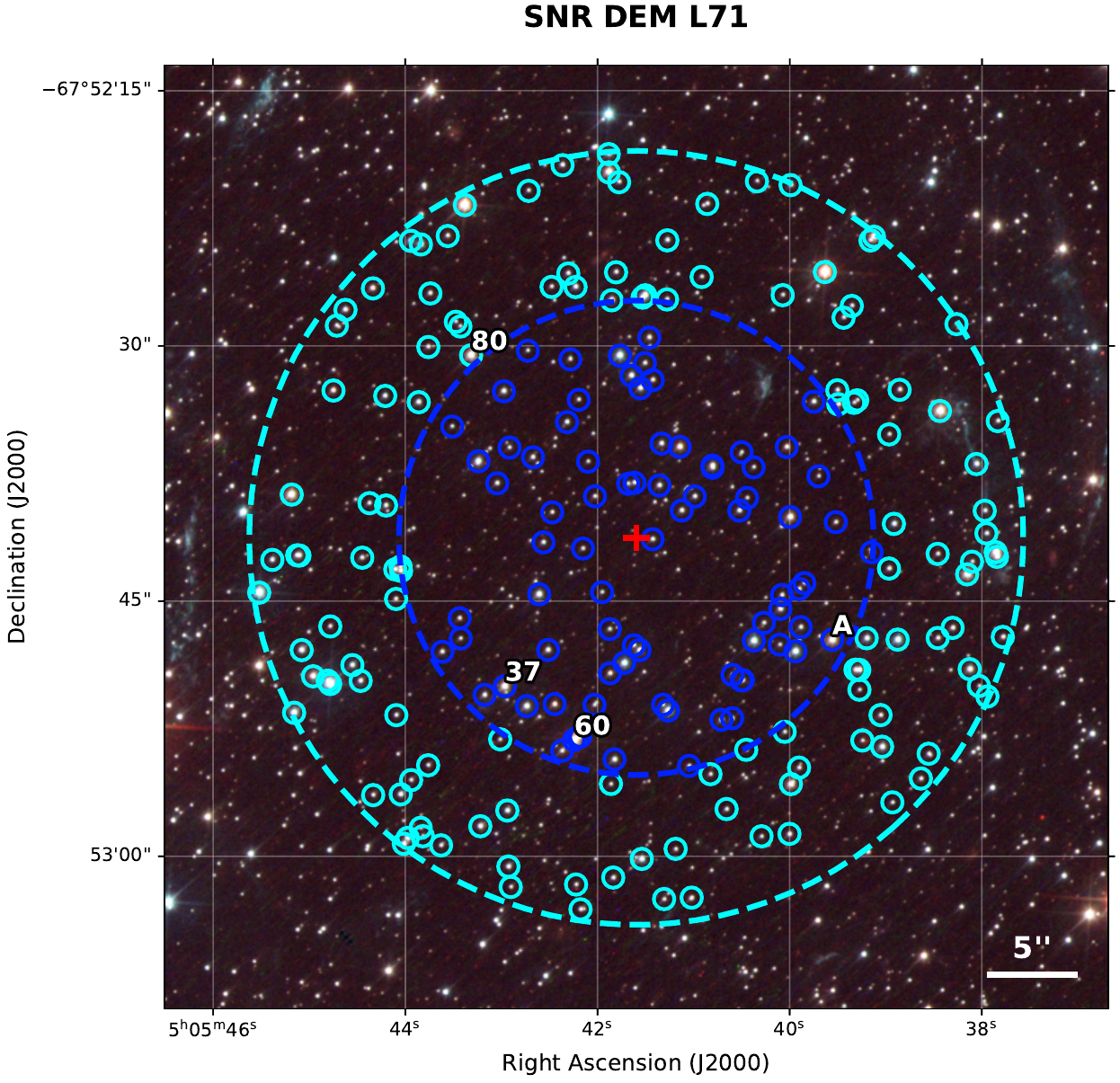}
    \caption{Left: HST H$\alpha$ image of DEM L71 showing the
revised explosion center and the primary and secondary search radii.
Stars within the search regions are marked with circles. Stars 37, 60,
80, and A are labeled because they lie close to the predicted
symbiotic models \citep{Wang2025} in the CMDs (Figures \ref{deml71_F555W_F814W} and \ref{deml71_F555W_F814W_closeup}).
Right: HST color-composite image of the same region, with the
same search regions and stellar candidates marked.}
    \label{DEM_L71_allstar_V23}
\end{figure*}

We then combine these possible angular displacements of surviving companions with the
positional uncertainty of the derived explosion center. To define
circular search regions, we adopt a circularized positional uncertainty
based on the projected R.A. and decl. uncertainties,
\begin{equation}
\sigma_{\rm center}
=
\left[
\frac{
\sigma_{\mathrm{R.A.}}^2+\sigma_{\mathrm{decl.}}^2
}{2}
\right]^{1/2}
\simeq 5\farcs84.
\end{equation}
For a two-dimensional Gaussian distribution, a radius of
$1.515\sigma_{\rm center}$ encloses 68.3\% of the probability,
corresponding to $r_{68} \simeq 8\farcs85$. Adding this positional
uncertainty, $r_{68}$, to the expected angular displacements of surviving MS and
helium-star companions gives radii of $\sim13\farcs95$ and
$\sim22\farcs75$ for the primary and secondary search regions,
respectively, as shown in Figure \ref{DEM_L71_searchradius}. The primary
search region is designed to include the expected velocities of the more
plausible surviving companions, whereas the secondary region provides a
more conservative search area that also includes companions with
unusually high transverse velocities. We mark all stars within the
primary and secondary search radii in the H$\alpha$ and color-composite
images, as shown in Figure \ref{DEM_L71_allstar_V23}.

\begin{figure*}[ht]
    \includegraphics[width=0.5\linewidth]{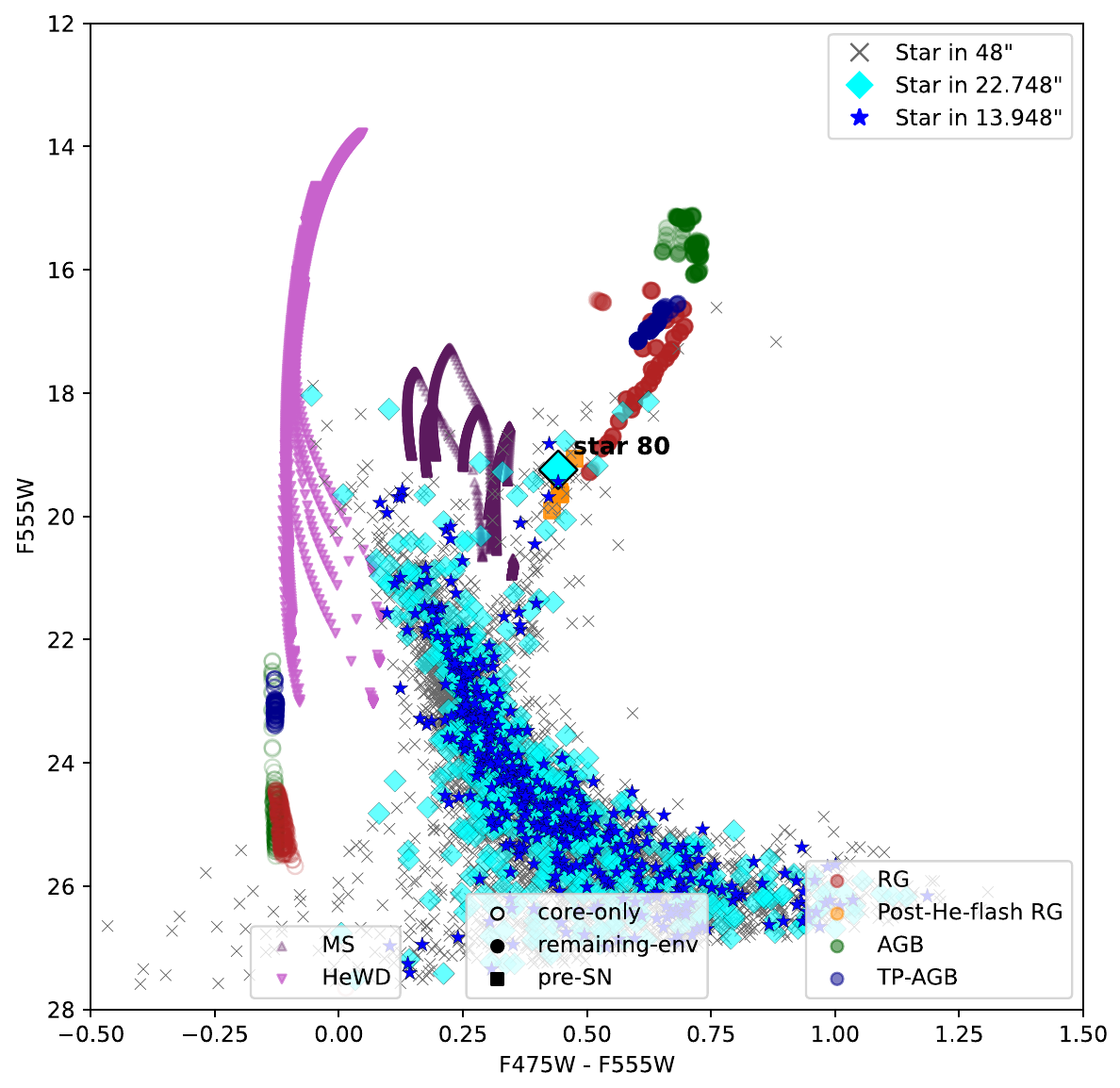}
    \includegraphics[width=0.5\linewidth]{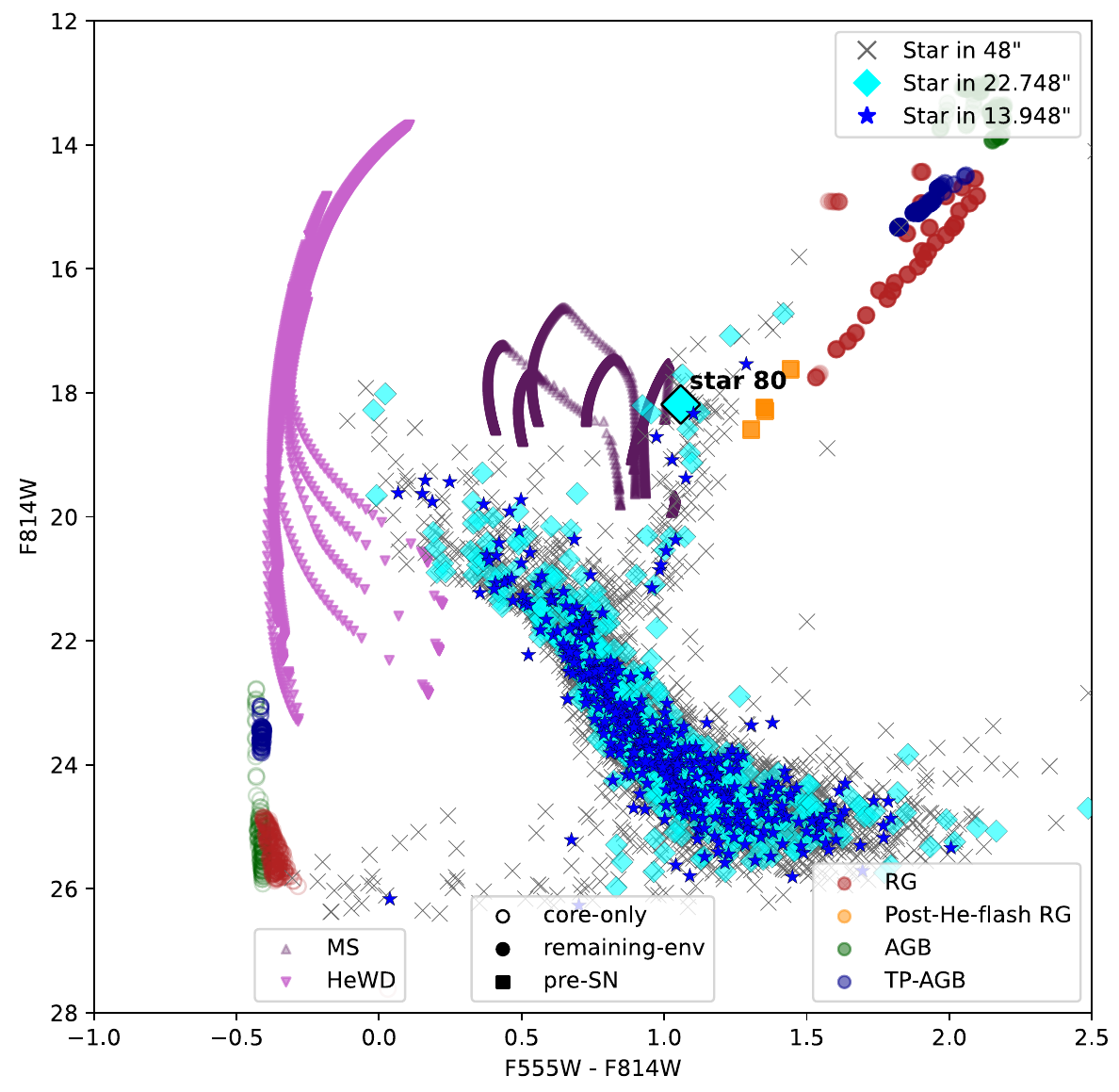}    
    \caption{CMDs of stars around the revised explosion site of DEM L71,
compared with predicted models of companion stars of SN Ia progenitors.
These models include post-impact evolutionary tracks of surviving MS
companions (curved tracks above the MS) and helium-star companions
(nearly vertical tracks to the left of the MS) from
\citet{Pan2012a, Pan2012b, Pan2013, Pan2014}, as well as
symbiotic-channel models from \citet{Wang2025}. The symbiotic models include RG, AGB, TP-AGB, and post-He-flash RG companions. For the RG, AGB, and TP-AGB models, open circles denote the core-only branches, while filled circles denote the branches with remaining envelopes. Filled squares indicate the pre-SN positions, with the orange squares marking the post-He-flash RG models.}
    \label{deml71_F555W_F814W}
\end{figure*}

\begin{figure*}[ht]
    \includegraphics[width=0.5\linewidth]{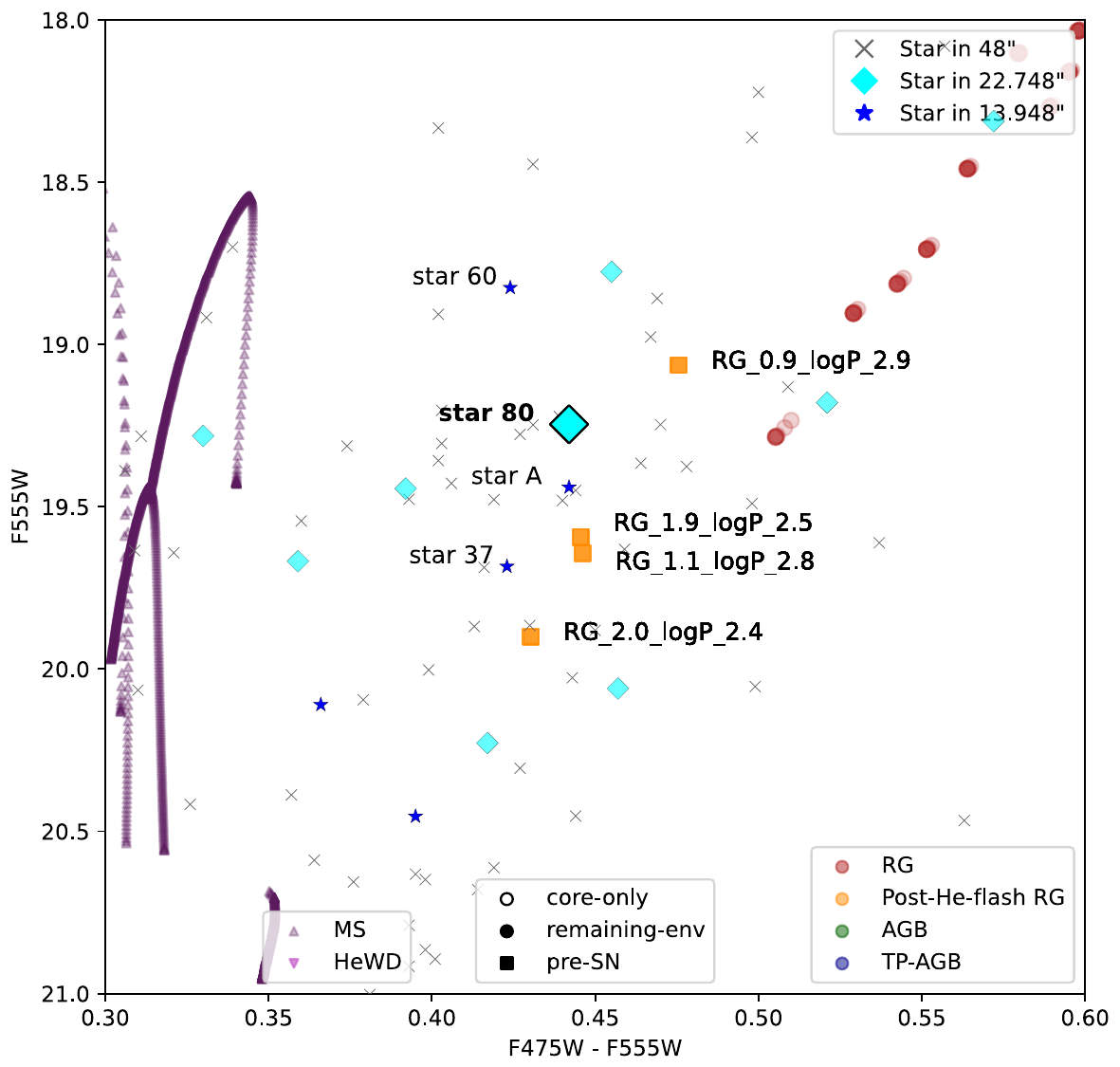}
    \includegraphics[width=0.5\linewidth]{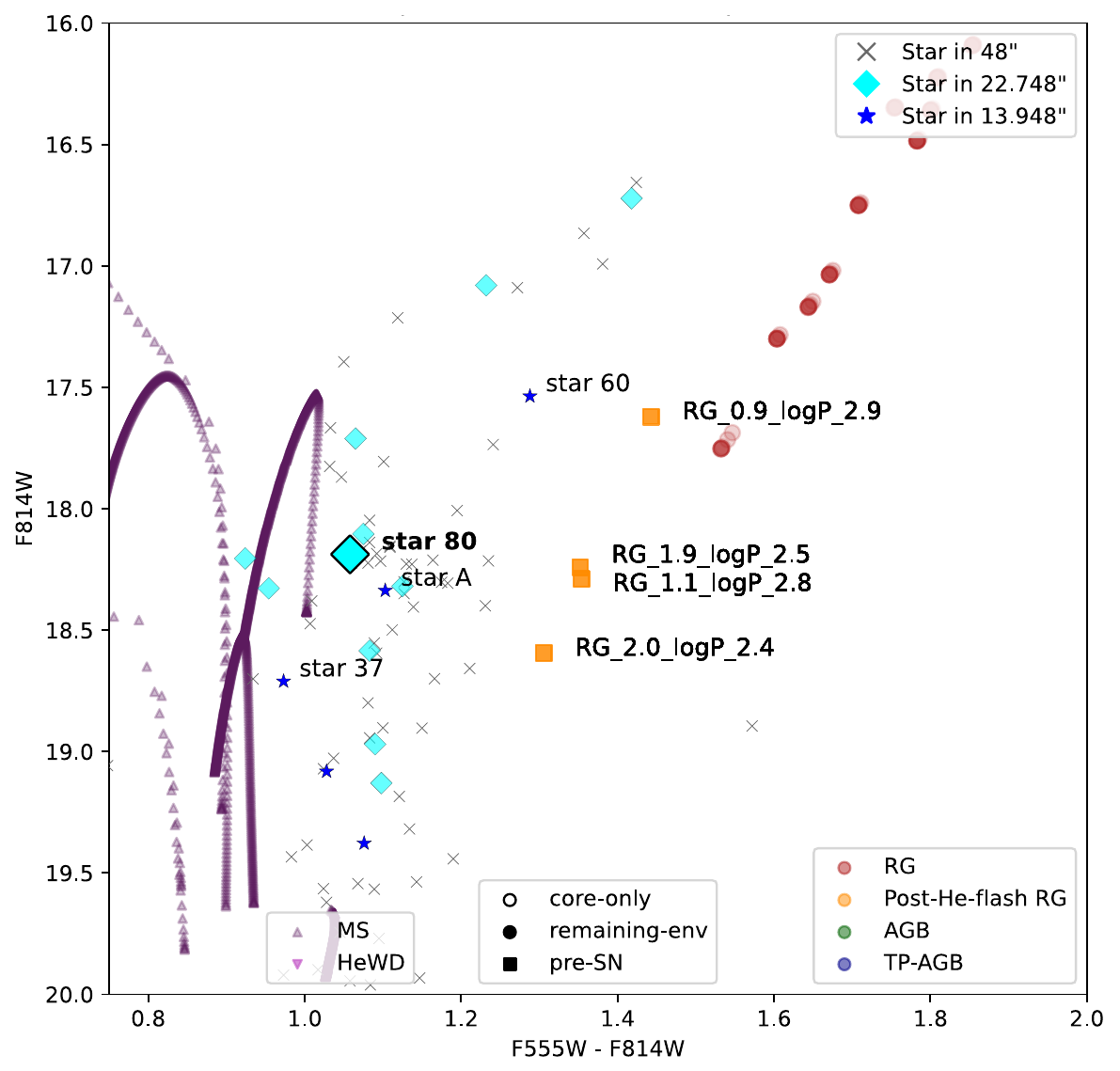}    
    \caption{Close-up views of Figure~\ref{deml71_F555W_F814W}, highlighting the region around Star 80 and the nearby companion models for SN Ia progenitors in the CMDs.}  
    \label{deml71_F555W_F814W_closeup}
\end{figure*}

\section{\bf Color--Magnitude Diagrams} \label{sec:}  
To identify a possible surviving companion of the SN progenitor in DEM L71,
we plot all stars within our primary and secondary search radii in the CMDs
and compare their locations with models of SN Ia companion stars
\citep{Pan2012a, Pan2012b, Pan2013, Pan2014, Wang2025}.

\subsection{\bf From Simulation to Observables} \label{sec:}  
Previous studies of SN Ia companion models primarily considered surviving
MS and helium-star companions
\citep{Pan2012a, Pan2012b, Pan2013, Pan2014}. 
Beyond these models, the symbiotic channel has long been considered as a possible SN Ia progenitor pathway \citep{Hachisu1996, Hachisu1999}.
More recent calculations
have extended the surviving-companion models to symbiotic systems, including RG,
AGB, TP-AGB, and post-He-flash RG companions \citep{Wang2025}. The RG,
AGB, and TP-AGB models describe their post-impact evolution, whereas the
post-He-flash RG models correspond to their pre-SN stages. Because the SN ejecta are expected to have only a limited impact on post-He-flash RG companions, their post-SN positions in the CMDs are expected to remain close to their pre-SN positions \citep{Wang2025}.

To compare the observable properties of stars with simulated models of SN Ia companions, we use the predicted stellar properties of the model companions to convert their luminosities into magnitudes in the HST photometric bands. This allows us to directly compare the locations of observed stars in the CMDs with the model predictions.
Assuming blackbody radiation, the synthetic magnitude can be written as
\begin{equation}
m_{S_\lambda}
= -2.5 \log_{10}
\left[
\frac{
\int S_\lambda \left( \pi B_\lambda \right)\, d\lambda
}{
\int \left( f_\nu^{0} c / \lambda^{2} \right) S_\lambda \, d\lambda
}
\left( \frac{R}{D} \right)^{2}
\right],
\end{equation}
where $S_\lambda$ is the sensitivity function of the HST filter at wavelength $\lambda$,
$B_\lambda$ is the Planck function, $R$ is the stellar radius,
$D$ is the distance to the companion star, and
$f_\nu^{0} = 3.631 \times 10^{-20}\ \mathrm{erg\ cm^{-2}\ s^{-1}\ Hz^{-1}}$
is the zero-point flux density of the AB magnitude system. In this study, we adopt the HST filters F475W, F555W, and F814W.
The resulting AB magnitudes are then converted to the Vega magnitude system.

\begin{deluxetable*}{cccccccc}
\centering
\tablecaption{Parameters of Post-He-Flash RG Companion Models}
\tablehead{
Model & $M_{\rm initial}$ & $M_{\rm final}$ & $\log (R/R_\odot)$ & $A$ & $\log g$ & $\log T_{\rm eff}$ & $M_{\rm He,core}$ \\
 & ($M_{\odot}$) & ($M_{\odot}$) &  & ($R_{\odot}$) & (dex) & (dex) & ($M_{\odot}$)}
\startdata
RG\_2.0\_logP\_2.4  & 2.0 & 0.94 & 0.97 & 335.43 & 2.47 & 3.67 & 0.44 \\
RG\_1.1\_logP\_2.8 & 1.1 & 0.71 & 1.05 & 564.78 & 2.19 & 3.66 & 0.47 \\
RG\_1.9\_logP\_2.5 & 1.9 & 0.96 & 1.06 & 388.17 & 2.30 & 3.66 & 0.45 \\
RG\_0.9\_logP\_2.9 & 0.9 & 0.57 & 1.22 & 684.59 & 1.75 & 3.64 & 0.47 
\enddata
\tablecomments{$M_{\rm initial}$ and $M_{\rm final}$ are the initial and final
masses of the companion, respectively; $R$ is the stellar radius,
$A$ is the binary separation, $g$ is the surface gravity,
$T_{\rm eff}$ is the effective temperature, and
$M_{\rm He,core}$ is the helium-core mass.}
\label{tab:models_updated}
\end{deluxetable*}

\subsection{\bf Photometric Search} \label{sec:}  

To search for a surviving companion of the SN progenitor in DEM L71, we have compiled 206 stars brighter than F555W $= 23.0$ mag within our primary (13\farcs95) and secondary (22\farcs75) search regions centered on the revised explosion center. Among the 206 stars, a total of 80 stars lie within the primary search radius and are considered the more likely surviving-companion candidates, while the remaining 126 stars lie between the primary and secondary search radii and are regarded as less likely candidates. These 206 stars are marked with circles in the close-up \ha\ and color-composite images (Figure \ref{DEM_L71_allstar_V23}). Their photometric data are listed in Table \ref{table:photometrydeml71}, in the order of increasing distance from the revised explosion center.

To understand the nature of these stars, we plot these 206 stars in the F555W versus F475W$-$F555W and F814W versus F555W$-$F814W CMDs (Figure \ref{deml71_F555W_F814W}). In the CMDs, the MS and RG branches are not well defined by the 206 stars alone. To better illustrate the MS and RG branches, we additionally include all stars brighter than $V = 23.0$ mag within a radius of $48\farcs0$ from the revised explosion center in the CMDs as a comparison population.

To assess whether any of these 206 stars could be surviving companions of the SN progenitor, we superimpose companion models on the CMDs (Figure \ref{deml71_F555W_F814W}), including post-impact evolutionary tracks for MS and helium-star companions \citep{Pan2014}, as well as symbiotic-channel companion models \citep{Wang2025}. Based on the locations of the stars in the CMDs, we identify four stars of particular interest, Stars 37, 60, 80, and A, that lie within or close to our primary search region and near the post-He-flash RG models among the symbiotic models \citep{Wang2025}.



Before discussing these four stars, we first clarify their designations. In \citet{Li2019}, stars within the search radii were numbered in order of increasing distance from the previously adopted explosion center. For consistency and ease of comparison, we retain the same numbers for stars already listed in \citet{Li2019}, including Stars 37, 60, and 80 (their stellar parameters from the VLT MUSE observations are listed in Table \ref{table:starkitdeml71}). Newly included stars are assigned letter designations, such as Star A.

Stars 37, 60, and A are located within the primary $13\farcs95$ search radius, while Star 80 lies just slightly beyond it at a distance of $14\farcs47$ from the explosion site (Figure~\ref{DEM_L71_allstar_V23}). Assuming negligible extinction, Stars 37, 60, 80, and A have F475W$-$F555W colors of approximately 0.42, 0.42, 0.44, and 0.44 mag, respectively, corresponding roughly to late-F spectral types. Their F555W-band luminosities are approximately 29, 63, 43, and 36 times the solar luminosity, respectively. These colors and luminosities are broadly consistent with those expected for the post-He-flash RG companion models \citep{Wang2025}.

In the F555W versus F475W$-$F555W CMD (left panel of Figure \ref{deml71_F555W_F814W}), Star 37 lies close to the Model RG\_2.0\_logP\_2.4, which has a $\log R$ of 0.97, a binary separation $A$ of 335.43 $R_{\odot}$, and hence $A/R=36$. Its $\log T_{\text{eff}}=3.67$ corresponds to $T_{\text{eff}}=4634 K$.
Star 60 lies near Model RG\_0.9\_logP\_2.9, with $\log R=1.22$, $A=684.59 R_{\odot}$, and hence $A/R=41$, and $\log T_{\text{eff}}=3.64$ corresponding to $T_{\text{eff}}=4339 K$.
Star 80 lies between three models: Model RG\_0.9\_logP\_2.9 above it and the two nearly overlapping Models RG\_1.1\_logP\_2.8 and RG\_1.9\_logP\_2.5 below it. The latter two have $\log R=$ 1.05 and 1.06, binary separations of 564.78 and 388.17 $R_{\odot}$, and hence $A/R=$ 50 and 34, respectively. Their $\log T_{\text{eff}}$ values are both approximately 3.66, corresponding to $T_{\text{eff}}=$ 4526 K and 4530 K, respectively. Likewise, Star A also lies close to these two overlapping Models RG\_1.1\_logP\_2.8 and RG\_1.9\_logP\_2.5. The fundamental parameters of the corresponding post-He-flash RG companion models are summarized in Table \ref{tab:models_updated}.

The post-He-flash models are expected to remain
close to their pre-SN positions in the CMDs after the SN explosion.
This behavior can be understood from their pre-SN evolution. These companions undergo a He flash prior to the explosion, a process that reduces the stellar radius and increases the binary separation. The resulting large separation-to-radius ratio ($A/R$) minimizes the SN's impact on
the surviving companion \citep{Wang2025}. Consequently, only limited changes in their CMD positions are expected after the SN explosion, making these post-He-flash companions difficult to distinguish from the local background stellar population.

Among these candidates, Star 80 is of particular interest because it also exhibits unusual radial kinematics \citep{Li2019}. Although it lies at a projected distance of $14\farcs47$ from our revised explosion center, it is only $0\farcs52$ beyond the primary search radius. Its photometric properties, peculiar kinematics, and location relative to the revised explosion center therefore motivate a closer examination in Section~\ref{subsec:star80}. Meanwhile, Stars 37, 60, and A are discussed together in Section \ref{subsec:otherstars}. The Gaia DR4 astrometric parameters and LMC membership probabilities of these four stars are listed in Table \ref{tab:gaia_dr4}, while their stellar parameters inferred from the dedicated GSP-Phot analysis for LMC members are listed in Table \ref{tab:gaia_dr4_lmc_stellar}.

\begin{deluxetable*}{cccccc}
\tabletypesize{\footnotesize}
\tablecaption{Physical Parameters of Knots within DEM L71 from Emission Measure\label{tab:n103b_em}}
\tablehead{
\colhead{} &
\colhead{HST} &
\colhead{} &
\colhead{} &
\colhead{VLT MUSE} &
\colhead{} \\
\colhead{ID} & 
\colhead{Surface Brightness} & 
\colhead{$n_e$} & 
\colhead{Mass} &
\colhead{$n_e$} &
\colhead{Mass} \\
\colhead{} &  
\colhead{($10^{-14}\ {\rm erg\ cm^{-2}\ s^{-1}\ arcsec^{-2}}$)} & 
\colhead{(cm$^{-3}$)} & 
\colhead{($10^{-4}\,M_\odot$)}&
\colhead{(cm$^{-3}$)} &
\colhead{($10^{-4}\,M_\odot$)}}
\startdata
\multicolumn{1}{l}{{\textbf{Group I}}}\\
 & 0.8-2.5 & 230-560& 180-340& 670-3560& 1130-1790 \\
\multicolumn{1}{l}{{\textbf{Group II}}}\\
 & 0.5-2.4 & 120-520 & 270-810& 780-2270& 910-1560 \\
\multicolumn{1}{l}{{\textbf{Group III}}}\\
 & 0.4-1.4 & 90-350 & 510-920& 670-5250& 620-1180 \\
\multicolumn{1}{l}{{\textbf{Group IV}}}\\
 & 0.7-1.4 & 160-450 & 20-80& 620-2540& 290-360 
\enddata
\label{table:SB}
\end{deluxetable*}


\section{\bf Circumstellar Medium Mass} \label{sec:csm}  

\begin{figure*}[]
    \centering
    \includegraphics[width=0.8\textwidth]{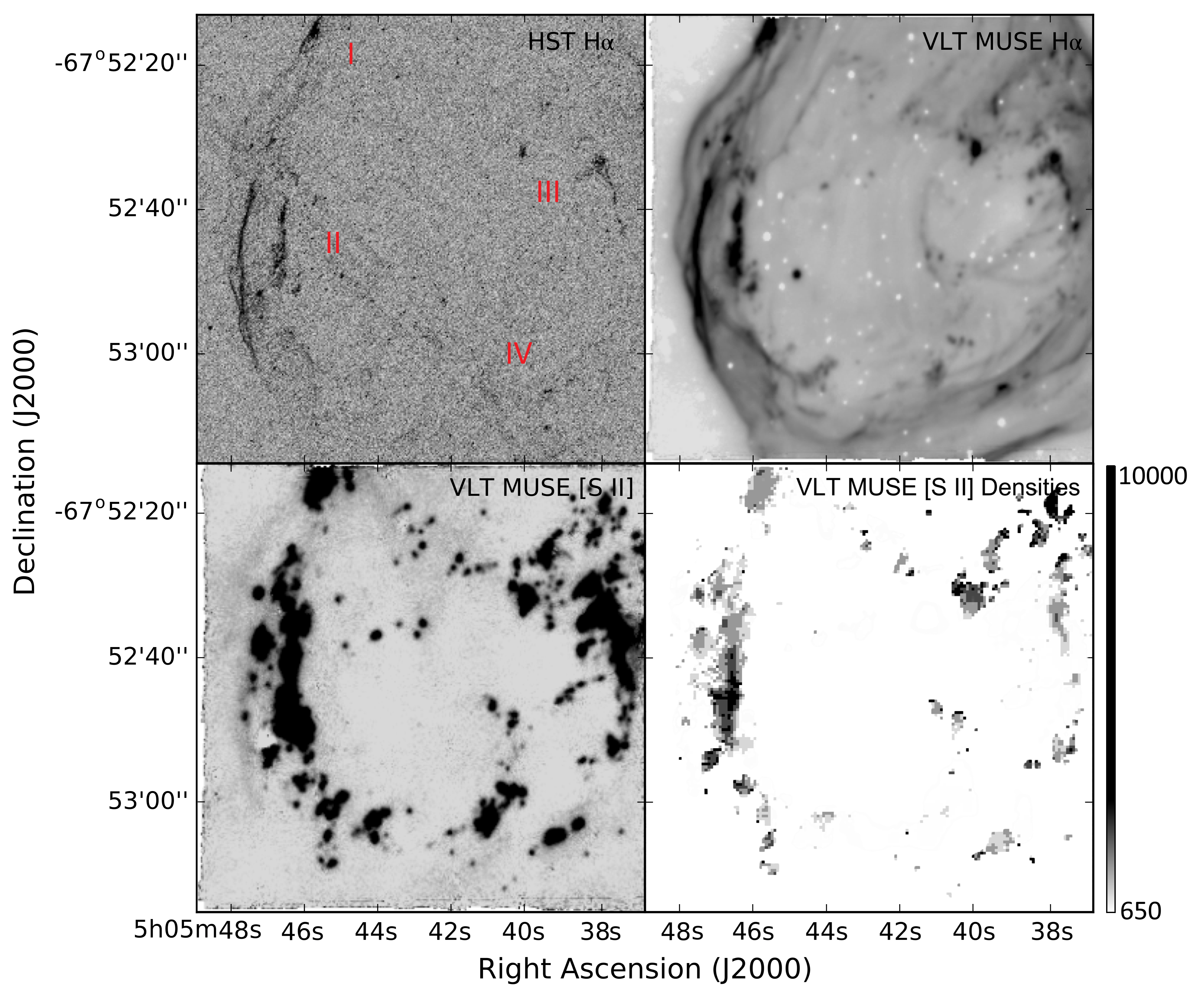}
    \caption{HST \ha\ and VLT MUSE \ha\ and \sii\ images of DEM L71, together with the electron density map derived from the \sii\ doublet ratio. The red labels I--IV in the HST \ha\ image mark the four groups of nebular knots analyzed in this work. The electron density map, shown in units of cm$^{-3}$, is produced from the VLT MUSE data after $2\times2$ spatial binning.}
    \label{line_imgs_deml71_sii_densities2}
\end{figure*}

The HST H$\alpha$ images are used to measure the surface brightness, root-mean-square (rms) electron density, and mass of the nebular knots within DEM L71. In the HST H$\alpha$ image, the nebular emission includes both shell structures and discrete knots (see Figure \ref{ds9_DEM_L71_plot}). A peripheral shell traces the Balmer-dominated forward shock, while inner shell-like structures are visible on the eastern and western sides of the remnant. Several discrete, compact knots are preferentially distributed along both the outer and inner shells, with very few knots seen in the central region. The optical emission features are generally consistent with the X-ray structure of the remnant. In X-rays, DEM L71 exhibits a double-shock structure \citep{Hughes2003, Rakowski2003}, in which the outer structure is associated with the forward shock, while the inner region is associated with reverse-shocked SN ejecta. The spatial distribution of the H$\alpha$ knots along these shell structures, rather than in the central region, supports an origin in shocked circumstellar or interstellar material rather than reverse-shocked ejecta. We have selected four regions of prominent knots, designated as Knots I–IV, as shown in Figure \ref{line_imgs_deml71_sii_densities2}.

The H$\alpha$ surface brightness (SB) of ionized gas can be expressed as $$\text{SB} \sim 1.9 \times 10^{-18} n_e^2 L_{\text{pc}} \, \text{erg} \, \text{cm}^{-2} \, \text{s}^{-1} \, \text{arcsec}^{-2},$$ assuming an electron temperature of $10^4$ K, where $n_e$ is the rms electron density and $L_{\text{pc}}$ is the emitting path length along the line of sight in parsecs. For each nebular knot, we measure the mean surface brightness and subtract a local background, as listed in Table \ref{table:SB}. We assume that extinction is negligible and therefore do not apply an extinction correction. The background-subtracted surface brightness is then converted to emission measure, where $\mathrm{EM} \equiv n_e^2 L_{\mathrm{pc}}$. Using reasonable assumptions for the emitting path length, we estimate the rms electron densities of the knots from the emission measure. We then estimate the knot masses from their rms electron densities and assumed volumes. To account for geometric uncertainties, we approximate each knot as an ellipsoid with major ($a$) and minor ($b$) axes. We constrain the volume between an upper limit proportional to $a^2b$ and a lower limit proportional to $b^2a$. These bounds allow us to derive a range for the total mass of the ionized nebular knots.

The knots in Groups I and II exhibit relatively strong H$\alpha$ emission, as shown in Figure \ref{line_imgs_deml71_sii_densities2}. We measure the background-subtracted surface brightness up to $2.5 \times 10^{-14} $ $ \mathrm{erg \, cm^{-2} \, s^{-1} \, arcsec^{-2}}$ and corresponding electron densities up to $\sim 550 $ $ \mathrm{cm^{-3}}$, as listed in Table \ref{table:SB}. 
These nebular knots have a recombination timescale of $t_{\rm rec} \sim 7.6 \times 10^4\,n_e^{-1} \approx 140$ yr, which is much shorter than the age of the remnant ($\sim 4360 \pm 290$ yr). This short recombination timescale indicates that the ionized gas must have been recently ionized, consistent with ongoing shock interactions. 

The high electron densities of these knots are more consistent with dense CSM than with the ambient ISM, while their preferential distribution along the shell structures rather than the central region disfavors an origin in reverse-shocked ejecta. In addition, variations in the physical properties of nebular knots among the five young Type Ia SNRs in the LMC appear to reflect an evolutionary effect \citep{Li2021}. Together, these properties support a circumstellar origin for the nebular knots in DEM L71.  

The derived ionized gas masses vary among the regions, with Groups II and III representing the most massive knots and having comparable masses (up to 8.1 $\times 10^{-2}$ $M_\odot$ and $9.2 \times 10^{-2}$ $M_\odot$, respectively), while Group I is somewhat less massive and Group IV contains the least mass ($2.0 \times 10^{-3} \, M_\odot - 8.0 \times 10^{-3} \, M_\odot$). Spatially, Groups II and III are located along the inner shell-like structures on the eastern and western sides (see Figure \ref{line_imgs_deml71_sii_densities2}), suggesting a roughly symmetric distribution of these two groups of dense knots. This distribution may reflect the explosion geometry or variations in the ambient density encountered by the shocks. The total mass of the nebular knots in DEM L71 is estimated to be $\sim 0.1$–$0.2 \, M_\odot$ from the HST observations. The masses of each group of knots are listed in Table~\ref{table:SB}.



The VLT MUSE observations are also used to estimate the electron densities of the nebular knots in DEM L71. \citet{Li2021} reported electron densities derived from the [\ion{S}{2}] doublet ratio ranging from $\sim 650$ to $\sim 10,000\,\mathrm{cm^{-3}}$. These high densities contrast strongly with those of the SNR shell rim ($\lesssim 100 \, \mathrm{cm^{-3}}$) and the ambient medium, providing further support for a circumstellar origin of the nebular knots. The distribution of the densities and knot locations within the remnant is shown in Figure \ref{line_imgs_deml71_sii_densities2}. The electron densities derived from the [\ion{S}{2}] doublet in the VLT MUSE data are expected to be higher than the rms densities inferred from the mean H$\alpha$ surface brightness in the HST data, because the [\ion{S}{2}] doublet ratio measures the local electron density of the emitting clumps, whereas the H$\alpha$ surface brightness provides a line-of-sight rms electron density. This difference suggests the presence of substructures within the dense knots and a volume filling factor less than unity. 

As a result, the total mass of the nebular knots derived from the VLT MUSE observations is $\sim 0.29-0.49 \, M_\odot$, while the HST
measurements give a lower mass of $\sim 0.10$--$0.21\,M_\odot$. 
The CSM structures are further discussed in Section \ref{subsec:csm_cd}. 

\begin{deluxetable*}{ccccc}
\tablecolumns{5}
\tablewidth{0pc}
\tablecaption{
Fitted Stellar Parameters of the Stars Close to Post-He-Flash RG models in the CMDs}
\tablehead{Star & T$_{\rm eff}$ (K) & log $g$ (dex) & [Fe/H] (dex) & $V_{r}$ (km s$^{-1}$) }
\startdata
37 & 5613 $\pm$ 200 & 3.8 $\pm$ 1.0 & -0.3 $\pm$ 0.2 & 254 $\pm$ 0 \\
60 & 4846 $\pm$ 200 & 3.0 $\pm$ 1.0 & -0.6 $\pm$ 0.2 & 278 $\pm$ 0 \\
80 & 5341 $\pm$ 200 & 2.8 $\pm$ 1.0 & -0.6 $\pm$ 0.2 & 213 $\pm$ 0 
\enddata
\tablecomments{From \citep{Li2019}.}
\label{table:starkitdeml71}
\end{deluxetable*}

\begin{deluxetable*}{cccccccccc}
\centering
\tabletypesize{\scriptsize}
\tablecaption{ Gaia DR4 Parameters of the Stars Close to Post-He-Flash RG models in the CMDs}
\tablehead{
Star & Gaia DR4 Source ID & $G$ &
$\varpi$ & $\varpi_{\rm bias}$ &
$\mu_{\alpha*}$ & $\mu_\delta$ & $\mu$ &
$P_{\rm LMC}$ & Unreliable \\
 & & (mag) &
(mas) & (mas) &
(mas yr$^{-1}$) & (mas yr$^{-1}$) &
(mas yr$^{-1}$) & & Astrometry
}
\startdata
37 & 4661472321593514496 & 19.39 &
$-0.2503\pm0.1447$ & $-0.0516$ &
$1.496\pm0.100$ & $0.039\pm0.096$ & 1.496 &
0.999172 & False \\

60 & 4661472321608334595 & 21.59 &
$-2.8893\pm0.0810$ & \nodata &
$1.117\pm0.054$ & $-0.300\pm0.052$ & 1.157 &
\nodata & True \\

80 & 4661472317273041792 & 18.92 &
$0.2237\pm0.1056$ & $-0.0536$ &
$1.700\pm0.077$ & $0.136\pm0.069$ & 1.705 &
0.999217 & False \\

A & 4661472321593508864 & 19.10 &
$0.0889\pm0.1177$ & $-0.0529$ &
$1.890\pm0.083$ & $0.134\pm0.077$ & 1.895 &
0.999273 & False
\enddata
\tablecomments{ 
$\varpi$ is the measured parallax before bias correction,
and $\varpi_{\rm bias}$ is the tentative parallax bias
provided by Gaia DR4.
$\mu_{\alpha*}$ and $\mu_\delta$ are the proper motions
in R.A. and decl., respectively,
and $\mu$ is the total proper motion.
$P_{\rm LMC}$ is the LMC membership probability
provided in the Gaia DR4 \texttt{lmc\_smc\_members} table.
The astrometric solution of Star 60 is flagged as unreliable.
}
\label{tab:gaia_dr4}
\end{deluxetable*}

\begin{deluxetable*}{ccccccc}
\centering
\tablecaption{ Stellar Parameters from the Dedicated Gaia DR4 GSP-Phot Analysis\\ for LMC Members in Table \ref{tab:gaia_dr4}}
\tablehead{
Star & $D$ & $T_{\rm eff}$ & $\log g$ &
$[\mathrm{Fe/H}]$ & $M$ & $R$ \\
 & (kpc) & (K) & (dex) & (dex) &
($M_\odot$) & ($R_\odot$)
}
\startdata
37 & $47.690_{-0.047}^{+0.048}$
   & $5277_{-29}^{+17}$
   & $2.944_{-0.005}^{+0.004}$
   & $-0.80_{-0.06}^{+0.07}$
   & $1.795_{-0.017}^{+0.017}$
   & $7.46_{-0.06}^{+0.05}$ \\

60 & \nodata & \nodata & \nodata
   & \nodata & \nodata & \nodata \\

80 & $47.434_{-0.029}^{+0.027}$
   & $4903_{-43}^{+43}$
   & $2.393_{-0.005}^{+0.005}$
   & $-0.36_{-0.08}^{+0.08}$
   & $0.920_{-0.012}^{+0.016}$
   & $9.56_{-0.10}^{+0.12}$ \\

A  & $47.836_{-0.064}^{+0.072}$
   & $5024_{-74}^{+89}$
   & $2.405_{-0.010}^{+0.012}$
   & $-0.59_{-0.17}^{+0.14}$
   & $0.897_{-0.019}^{+0.019}$
   & $9.30_{-0.20}^{+0.20}$
\enddata
\tablecomments{
The stellar parameters are obtained from the dedicated
GSP-Phot analysis for LMC members in the Gaia DR4
\texttt{lmc\_smc\_members} table, adopting an LMC-specific
distance prior centered on 49.6 kpc.
The uncertainties are derived from the lower and upper
limits provided in the catalog.
No corresponding data are available for Star 60.
}
\label{tab:gaia_dr4_lmc_stellar}
\end{deluxetable*}

\section{\bf Discussions} \label{sec:discussions}  

Using the CMDs, our photometric search identifies four possible surviving-companion candidates. Our discussion first focuses on Star 80, followed by Stars 37, 60, and A. We then discuss the CSM structures and their implications for the SN progenitor system.

\subsection{\bf Star 80} \label{subsec:star80}  


Within DEM L71, Star 80 stands out as a possible surviving
companion candidate for five reasons: first, its peculiar radial
kinematics \citep{Li2019}; second, its location close to the boundary of our updated primary search region, which incorporates the 68.3\% confidence radius of the revised explosion center; third, it lies close to the
post-He-flash RG models \citep{Wang2025} in the CMDs; fourth, its stellar parameters inferred from the VLT MUSE spectroscopy \citep{Li2019} and the dedicated Gaia DR4 GSP-Phot analysis assuming LMC membership \citep{Gaia2026LMC} are generally consistent with those expected for a post-He-flash RG companion \citep{Wang2025}; 
and fifth, its distance inferred from spectroscopy and its high LMC membership probability \citep{Gaia2026LMC} suggest that it likely belongs to the LMC. We discuss these five considerations in detail below.

First, Star 80 has a radial velocity of 213$\pm$0 km s$^{-1}$, which differs by $57$ km s$^{-1}$ from the mean of the underlying stellar population, $270$ km s$^{-1}$ \citep{Li2019}. This offset corresponds to more than $2.5\sigma$ from the mean and is therefore unusual relative to the local stellar population. However, the absolute value of this velocity offset is modest and remains consistent with the expected linear runaway velocity of surviving RG companions, $\lesssim100$ km s$^{-1}$ \citep{Pan2014, Li2017}. This combination makes the kinematics of Star 80 particularly intriguing.

Second, Star 80 is located very close to the boundary of our primary
search region. We adopt the 68.3\% confidence region for the positional
uncertainty of the explosion center, corresponding to a radius of
$8\farcs85$. Our primary and secondary search radii are $13\farcs95$
and $22\farcs75$, respectively. Star 80 is located $14\farcs47$ from
the revised explosion center, only $0\farcs52$ beyond the primary
search radius. Such a small offset is comparable to the systematic
uncertainty associated with the GMM analysis \citep{Li2026}, since
reasonable choices such as the width of the surface-brightness extraction region, 
the fitting range selected within that region, sampled position angles, or
number of Gaussian components may affect the derived explosion
center and its uncertainty to some extent. Therefore, the slight offset of Star 80
beyond the primary search region does not indicate that it is not sufficiently close to the explosion center.

Third, in the F555W versus F475W$-$F555W CMD, Star 80 exhibits photometric
properties close to three post-He-flash RG models \citep{Wang2025}.
As shown in Figures \ref{deml71_F555W_F814W} and
\ref{deml71_F555W_F814W_closeup}, Star 80 has
F475W$-$F555W $\simeq 0.44$ and F555W $\simeq 19.25$ mag. The three
nearby post-He-flash RG models span approximately
F475W$-$F555W $\simeq 0.44$--$0.48$ and
F555W $\simeq 19.1$--$19.7$ mag. Thus, Star 80 has a color comparable
to those of these models and an F555W magnitude within their range.
In the post-He-flash RG scenario of \citet{Wang2025}, companion stars
undergo the helium flash before the SN explosion. The subsequent
contraction of the companion and increase in binary separation result
in a large ratio of the binary separation to the companion radius
($A/R$), thereby reducing the impact of the SN ejecta on the
companion. Consequently, the post-SN position is expected to remain close to the
pre-SN position in the CMDs. Star 80 also lies near the edge of the
ordinary RG model distribution, and therefore an ordinary RG companion
cannot be excluded based on the CMD alone. For comparison, in the F814W versus F555W$-$F814W
CMD, Star 80 is also located close to MS model C \citep{Pan2014}.


Fourth, the stellar parameters of Star 80 inferred from spectroscopy
are broadly consistent with the expectations for post-He-flash RG
models \citep{Wang2025}. The VLT MUSE spectrum of Star 80 gives an effective temperature of
$T_{\rm eff}=5341$ K and a surface gravity of $\log g=2.8$ dex
(Table \ref{table:starkitdeml71}; \citealt{Li2019}). These values are
hotter and higher, respectively, than those generally expected for
standard RGs, which typically have $T_{\rm eff}\lesssim5000$ K and
$\log g\lesssim2.5$ dex. According to \citet{Wang2025}, pre-SN
post-He-flash RG models tend to occupy the edges of the stellar
population and exhibit relatively low luminosities, high surface
temperatures, and high surface gravities. The three post-He-flash RG
models located near Star 80 in the CMDs have $T_{\rm eff}=4339$, 4526,
and 4530 K, with corresponding surface gravities of $\log g=1.75$,
2.19, and 2.30 dex, respectively. Overall, although the spectroscopic
parameters of Star 80 do not exactly match those of these three models,
they are qualitatively consistent with the hotter and higher-gravity
characteristics expected for post-He-flash RG companions. 

Given the high LMC membership probability of 99.92\%
for Star 80 from Gaia DR4 (Table \ref{tab:gaia_dr4}), we also examine its stellar
parameters under the assumption of LMC membership.
The dedicated Gaia DR4 GSP-Phot analysis \citep{Gaia2026LMC}
gives an effective temperature of $T_{\rm eff}=4903$ K, a surface gravity of $\log g=2.393$ dex, a stellar mass of $0.920\,M_\odot$, and a stellar radius of $9.56\,R_\odot$. The corresponding distance inferred using the LMC-specific distance prior centered on 49.6 kpc is $47.434_{-0.029}^{+0.027}$ kpc (Table \ref{tab:gaia_dr4_lmc_stellar}). Compared with the spectroscopic results, the effective temperature and surface gravity inferred from Gaia DR4 are closer to those of the post-He-flash RG models. Furthermore, its inferred stellar mass and radius fall within the ranges of the post-He-flash RG models listed in Table \ref{tab:models_updated}. These stellar parameters are broadly consistent with those expected for a post-He-flash RG companion, although they alone are insufficient to distinguish a surviving companion from an ordinary RG.

Fifth, Star 80 can be located at approximately the distance of the LMC
\citep{Li2019}. As noted by \citet{Li2019}, assuming a stellar mass of
$\sim 1\,M_\odot$, the spectral fit gives an absolute visual magnitude
of $M_V=1.33$ mag. Given its observed F555W magnitude of 19.25 mag, this gives an approximate distance modulus of $\sim17.9$ mag, corresponding to a distance of $\sim38$ kpc. However, if a higher stellar mass of
$\sim1.69\,M_\odot$ is adopted, the inferred distance increases to
$\sim50$ kpc, consistent with the distance to the LMC. This supports
the possibility that Star 80 is physically associated with DEM L71.

Interestingly, the LMC membership probability of Star 80
was already as high as 99.58\% based on Gaia DR3
\citep{JimenezArranz2023}, and has increased even further
to 99.92\% in Gaia DR4 \citep{Gaia2026LMC}, as listed in Table \ref{tab:gaia_dr4}.
As described in Section \ref{subsec:gaia},
the membership score is derived using a neural network
classifier based on 11 astrometric and photometric observables,
including positions, parallaxes and their uncertainties,
proper motions and their uncertainties, and the
$G$, $G_{\rm BP}$, and $G_{\rm RP}$ magnitudes.
It is worth noting that the measured parallax and its
uncertainty are already taken into account in the
membership classification.
Both classification results based on Gaia DR3 and DR4
strongly suggest that Star 80 belongs to the LMC.

To further assess the LMC membership of Star 80,
we examine its parallax measurements in more detail.
Gaia DR3 reports a parallax of $0.352\pm0.168$ mas,
while Gaia DR4 gives a parallax of $0.2237\pm0.1056$ mas
(Table \ref{tab:gaia_dr4}).
Although the parallax uncertainty has decreased by
approximately 37\%, the measured parallax has also
decreased by approximately 36\%.
Consequently, the observed fractional parallax uncertainty
remains nearly unchanged, from approximately 48\% in DR3
to 47\% in DR4.
As discussed by \citet{BailerJones2015},
distance estimates obtained by directly inverting
the parallax become unreliable when the fractional
parallax uncertainty exceeds approximately 20\%
(see also \citealt{Luri2018}).
Therefore, directly inverting the parallax does not
provide a reliable distance estimate for Star 80.

We further compare the measured parallaxes with
the expected parallax at the LMC distance ($\sim0.020$ mas).
The discrepancy has decreased from $1.98\sigma$ in DR3
to $1.93\sigma$ in DR4 before parallax bias correction.
After applying the tentative parallax bias of
$-0.0536$ mas provided by Gaia DR4 \citep{Hernandez2026}, the corrected
parallax is $0.2773$ mas, differing from the expected
LMC parallax by $2.44\sigma$ based on the reported
parallax uncertainty. Even after this correction,
the observed fractional parallax
uncertainty remains as large as 38\%, almost twice the
20\% discussed by \citet{BailerJones2015}, making a distance
estimate from inverting the corrected parallax unreliable.
Although the measured parallax favors a foreground location,
the parallax measurements alone are insufficient to rule out
the LMC membership of Star 80.

Therefore, we consider the combined astrometric and photometric properties of Star 80 rather than relying on the parallax alone. The remarkably high LMC membership probabilities obtained from both Gaia DR3 and DR4 strongly suggest that Star 80 belongs to the LMC. We also note that the distance of 47.43 kpc inferred from the dedicated Gaia DR4 GSP-Phot analysis is consistent with an LMC location but is based on an LMC-specific distance prior and thus does not provide an independent constraint on LMC membership.


In addition to the above considerations, we also report
the Gaia DR4 proper motion measurements of Star 80:
$\mu_{\alpha*}=1.700\pm0.077$ mas yr$^{-1}$ and
$\mu_\delta=0.136\pm0.069$ mas yr$^{-1}$
(Table \ref{tab:gaia_dr4}).
The uncertainties have decreased by approximately 69\%
compared with Gaia DR3.
A detailed Gaia analysis of Star 80 and the underlying stellar population, including the implications for the surviving-companion scenario, will be presented in a separate study.

Overall, although none of these five reasons alone is fully conclusive or sufficient to confirm Star 80 as the surviving companion of the SN Ia, all five individually point toward this possibility. Taken together, they make Star 80 an intriguing candidate for the surviving companion of the SN progenitor in DEM L71.

\subsection{{\bf Stars 37, 60, and A}} \label{subsec:otherstars}

Stars 37, 60, and A are also surviving-companion candidates, as they are located within our primary search radius (Figure \ref{DEM_L71_allstar_V23}). In the CMDs (Figure \ref{deml71_F555W_F814W_closeup}), these stars generally lie along the RG branch of the underlying stellar population. Compared with the surviving-companion models, they are located between the post-He-flash RG models \citep{Wang2025} and the surviving MS models \citep{Pan2014}. Therefore, the CMDs alone cannot fully determine their nature. 

For the stars with available spectroscopic parameters (Table \ref{table:starkitdeml71}), Star 37 has a higher effective temperature and surface gravity than expected for the post-He-flash RG models, and its spectroscopic properties are more consistent with a surviving MS star. Its radial velocity of 254 km s$^{-1}$ differs from the mean of the underlying stellar population by only $\sim0.7\sigma$ \citep{Li2019}, making it a less likely surviving-companion candidate. Gaia DR4 gives an LMC membership probability of 99.92\% for Star 37. 
Assuming that it belongs to the LMC, 
its effective temperature ($T_{\rm eff}=5277$ K),
surface gravity ($\log g=2.944$ dex), and stellar mass
($1.795\,M_\odot$) inferred from Gaia DR4
(Table \ref{tab:gaia_dr4_lmc_stellar}) are also higher
than those of the post-He-flash RG models
(Table \ref{tab:models_updated}), while its stellar
radius ($7.46\,R_\odot$) is smaller. Star 60 has stellar parameters broadly compatible with the post-He-flash RG models, but its radial velocity of 278 km s$^{-1}$ differs from the mean of the underlying stellar population by only $\sim0.4\sigma$ \citep{Li2019}, also making it a less likely candidate. Gaia DR4 gives a parallax of $-2.8893\pm0.0810$ mas
for Star 60, but its astrometry is flagged as unreliable
(Table \ref{tab:gaia_dr4}).
In addition, its $G$-band magnitude of 21.59 mag is fainter than the magnitude limit ($G<20.5$ mag) adopted for the Gaia DR4 LMC base sample \citep{Gaia2026LMC}. Therefore, no LMC membership probability is available for Star 60.

For Star A, Gaia DR4 gives an LMC membership probability
of 99.93\%. Assuming that it belongs to the LMC,
its effective temperature ($T_{\rm eff}=5024$ K),
surface gravity ($\log g=2.405$ dex), stellar mass
($0.897\,M_\odot$), and stellar radius ($9.30\,R_\odot$)
are similar to those of Star 80
(Table \ref{tab:gaia_dr4_lmc_stellar}) and are broadly
consistent with the post-He-flash RG models (Table \ref{tab:models_updated}). However, its radial velocity and independently determined spectroscopic parameters are not currently available. Future spectroscopic studies of Star A will therefore be important for further assessing its nature and determining whether Star 80 remains the most intriguing candidate. The identification of the surviving companion remains uncertain until Star A is further studied.



\subsection{{\bf Circumstellar Medium Structures}} \label{subsec:csm_cd}

The HST and VLT MUSE H$\alpha$ images reveal a non-uniform distribution of the nebular emission in DEM L71, with prominent shell-like structures and compact knots mostly on the eastern and western sides of the remnant (Figure \ref{line_imgs_deml71_sii_densities2}). The VLT MUSE [\ion{S}{2}] image further shows that the emitting gas is highly clumpy rather than forming a smooth, spherical distribution, while relatively little emission is seen near the center.

In the SD scenario, \citet{Hachisu2008} showed that material stripped from the companion by winds from an accreting WD can form a circumstellar torus on the orbital plane, and subsequent interactions between the WD wind and the torus can produce an hourglass structure. In the CD scenario, aspherical CSM structures can arise through common-envelope ejection and interactions with jets \citep{Kashi2011, Tsebrenko2013, Soker2014}. The presence of CSM in DEM L71 is consistent with either an SD \citep{Whelan1973, Nomoto1982} or CD scenario \citep{Kashi2011, Tsebrenko2013, Soker2014}, while its aspherical structure is consistent with the latter.  The corresponding CSM mass estimates are presented in Section \ref{sec:csm}.

\section{\bf Summary} \label{sec:summary}  

We reassessed the SN explosion site of the Type Ia SNR DEM~L71 and
searched for a possible surviving companion of its SN progenitor. To
define the search region, we applied the GMM analysis to the
Balmer-dominated filaments of DEM~L71 in the HST H$\alpha$ image and
derived a revised explosion center with a positional uncertainty of
$8\farcs85$ at the 68.3\% confidence level. We then combined this
positional uncertainty with the expected angular displacement of
surviving companions over the age of DEM~L71 and defined a primary
search radius of $13\farcs95$.

We then examined possible surviving-companion candidates within and
around the primary search region. Among these stars, Star 80 stands out as the most intriguing
surviving-companion candidate. This is based on several considerations: its peculiar
radial velocity, its location close to the revised primary search
region, its photometric properties in the CMDs, its stellar parameters inferred from spectroscopy and Gaia DR4,
and its distance inferred from spectroscopy and its high LMC membership probability. 

Regarding its radial kinematics, 
Star 80 was previously reported as a possible surviving companion 
because its radial velocity differs
from the mean of the underlying stellar population by
more than $2.5\sigma$ \citep{Li2019}. However, Star 80 was relatively far from the previous explosion site, and the uncertainty of that explosion site was not well quantified. If Star 80 were the surviving
companion, it would require an unusually large proper motion.

With our revised explosion center and its uncertainty,
Star 80 lies only $0\farcs52$ beyond the primary search radius. The required proper motion is therefore much
smaller than previously estimated.
This small offset from the
primary search radius can arise from different GMM settings.
Photometrically, Star 80 lies close to the post-He-flash RG models
of \citet{Wang2025} in the CMDs. It also lies near the edge of the ordinary RG branch,
so neither an ordinary RG nor a surviving RG companion
can be ruled out from the CMDs alone. Spectroscopically, its stellar parameters are broadly consistent
with those expected for an RG companion that has experienced a helium
flash before the SN explosion. 
The spectroscopic analysis can also place Star 80 at about
the LMC distance \citep{Li2019}. 
The LMC membership probability of Star 80 was already
as high as 99.58\% based on Gaia DR3 \citep{JimenezArranz2023}
and has increased to 99.92\% in Gaia DR4 \citep{Gaia2026LMC}.
Given the large fractional parallax uncertainty, a distance
estimate from inverting the parallax is unreliable \citep{BailerJones2015}.
The remarkably high LMC membership probabilities,
derived by taking into account multiple astrometric and
photometric observables, strongly suggest that Star 80
belongs to the LMC. 
Assuming LMC membership, its stellar parameters inferred
from the dedicated Gaia DR4 GSP-Phot analysis are also broadly
consistent with those of the post-He-flash RG models.
Taken together, these considerations make Star 80 an
intriguing candidate for the surviving companion of the SN progenitor in DEM L71.

Three other possible surviving-companion candidates, Stars 37, 60, and A, are located within our primary search region. In the CMDs, they lie between the post-He-flash RG models and the surviving MS models. Star 37 has spectroscopic properties more consistent with a surviving MS star, while its radial velocity differs from the mean of the underlying stellar population by only $\sim0.7\sigma$. Given its high LMC membership probability of 99.92\%,
we also examine its stellar parameters inferred from Gaia DR4
under the assumption of LMC membership. Its effective temperature,
surface gravity, and stellar mass
are also higher than those of the post-He-flash RG models,
while its stellar radius is smaller. Star 60 has stellar parameters broadly compatible with the post-He-flash RG models, but its radial velocity differs from the mean by only $\sim0.4\sigma$. For Star A, Gaia DR4 gives a high LMC membership probability of 99.93\%.
Assuming LMC membership, its stellar parameters inferred
from Gaia DR4 are similar to those of Star 80.
Taken together, Stars 37 and 60 appear less likely to be
surviving companions than Star 80, while Star A remains
an important candidate for further spectroscopic study.

Regarding the CSM, the HST H$\alpha$ image and the VLT MUSE H$\alpha$ and [\ion{S}{2}] images reveal a non-uniform distribution of nebular emission, with shell-like structures and compact knots mainly on the eastern and western sides of DEM L71. The estimated total mass of the ionized nebular knots is $\sim0.10$--$0.21\,M_\odot$ based on the HST measurements and $\sim0.29$--$0.49\,M_\odot$ based on the VLT MUSE observations. This difference partly reflects the different electron-density diagnostics: the HST H$\alpha$ measurements provide rms electron densities, whereas the [\ion{S}{2}] line ratio measures the local electron density of the emitting clumps. The presence of CSM in DEM L71 is compatible with either an SD or CD scenario, while its aspherical structure is consistent with the latter.

A more complete investigation of all candidate stars will be presented in a separate study, including a detailed analysis of the Gaia DR4 proper motions of the candidate stars and the underlying stellar population. Future spectroscopic observations of all candidate stars are also needed to measure their radial and/or rotational velocities and stellar parameters. In particular, the radial velocity and stellar parameters of Star A will be determined in our next work to further assess its nature.

\clearpage
\LongTables
\begin{deluxetable*}{ccccccccc}
\tablecolumns{9}
\tabletypesize{\scriptsize}
\tablewidth{0pc}
\tablecaption{Stars Brighter Than F555W $=23.0$ mag Near our Center of Dem L71}
\tablehead{ \colhead{Star} & \colhead{r (arcsec)} & \colhead{R.A. (J2000)} & \colhead{Decl. (J2000)} & \colhead{F475W} & \colhead{F555W} & \colhead{F814W} & \colhead{F475W-F555W} & \colhead{F555W-F814W} }
\startdata
- & 0.96 & 05:05:41.43 & -67:52:41.34 & $22.12 \pm 0.01$ & $21.88 \pm 0.01$ & $21.27 \pm 0.01$ & $0.24 \pm 0.01$ & $0.60 \pm 0.01$ \\
- & 3.12 & 05:05:41.12 & -67:52:39.65 & $21.96 \pm 0.01$ & $21.63 \pm 0.01$ & $21.07 \pm 0.01$ & $0.33 \pm 0.01$ & $0.56 \pm 0.01$ \\
- & 3.19 & 05:05:42.15 & -67:52:41.89 & $22.82 \pm 0.01$ & $22.54 \pm 0.01$ & $21.80 \pm 0.01$ & $0.28 \pm 0.01$ & $0.73 \pm 0.01$ \\
- & 3.21 & 05:05:41.68 & -67:52:38.08 & $22.94 \pm 0.01$ & $22.73 \pm 0.01$ & $22.08 \pm 0.01$ & $0.21 \pm 0.01$ & $0.64 \pm 0.02$ \\
- & 3.24 & 05:05:41.62 & -67:52:38.02 & $22.09 \pm 0.01$ & $21.91 \pm 0.01$ & $21.40 \pm 0.01$ & $0.18 \pm 0.01$ & $0.51 \pm 0.01$ \\
- & 3.36 & 05:05:41.36 & -67:52:38.18 & $21.69 \pm 0.01$ & $21.49 \pm 0.01$ & $21.04 \pm 0.01$ & $0.21 \pm 0.01$ & $0.45 \pm 0.01$ \\
- & 3.44 & 05:05:42.03 & -67:52:38.82 & $22.75 \pm 0.01$ & $22.44 \pm 0.01$ & $21.75 \pm 0.01$ & $0.31 \pm 0.01$ & $0.69 \pm 0.01$ \\
- & 3.78 & 05:05:41.95 & -67:52:44.45 & $23.10 \pm 0.01$ & $22.86 \pm 0.01$ & $22.17 \pm 0.01$ & $0.24 \pm 0.02$ & $0.69 \pm 0.02$ \\
- & 4.21 & 05:05:40.99 & -67:52:38.83 & $22.00 \pm 0.01$ & $21.82 \pm 0.01$ & $21.35 \pm 0.01$ & $0.17 \pm 0.01$ & $0.47 \pm 0.01$ \\
- & 5.16 & 05:05:42.47 & -67:52:39.76 & $22.73 \pm 0.01$ & $22.44 \pm 0.01$ & $21.75 \pm 0.01$ & $0.29 \pm 0.01$ & $0.69 \pm 0.01$ \\
- & 5.30 & 05:05:42.10 & -67:52:36.78 & $23.21 \pm 0.01$ & $22.88 \pm 0.01$ & $22.22 \pm 0.01$ & $0.32 \pm 0.02$ & $0.66 \pm 0.02$ \\
- & 5.46 & 05:05:42.56 & -67:52:41.53 & $22.14 \pm 0.01$ & $21.95 \pm 0.01$ & $21.42 \pm 0.01$ & $0.20 \pm 0.01$ & $0.52 \pm 0.01$ \\
- & 5.59 & 05:05:41.87 & -67:52:46.62 & $22.76 \pm 0.01$ & $22.52 \pm 0.01$ & $21.91 \pm 0.01$ & $0.24 \pm 0.01$ & $0.61 \pm 0.01$ \\
- & 5.74 & 05:05:41.33 & -67:52:35.72 & $21.70 \pm 0.01$ & $21.50 \pm 0.01$ & $21.06 \pm 0.01$ & $0.20 \pm 0.01$ & $0.44 \pm 0.01$ \\
- & 5.92 & 05:05:41.15 & -67:52:35.91 & $20.85 \pm 0.01$ & $20.45 \pm 0.00$ & $19.38 \pm 0.00$ & $0.40 \pm 0.01$ & $1.08 \pm 0.01$ \\
- & 6.09 & 05:05:40.80 & -67:52:37.14 & $21.99 \pm 0.01$ & $21.85 \pm 0.01$ & $21.34 \pm 0.01$ & $0.14 \pm 0.01$ & $0.51 \pm 0.01$ \\
- & 6.17 & 05:05:40.81 & -67:52:37.01 & $21.28 \pm 0.01$ & $21.05 \pm 0.00$ & $20.37 \pm 0.01$ & $0.23 \pm 0.01$ & $0.69 \pm 0.01$ \\
- & 6.27 & 05:05:40.52 & -67:52:39.66 & $21.66 \pm 0.01$ & $21.48 \pm 0.01$ & $21.07 \pm 0.01$ & $0.19 \pm 0.01$ & $0.41 \pm 0.01$ \\
- & 6.32 & 05:05:41.62 & -67:52:47.57 & $22.60 \pm 0.01$ & $22.28 \pm 0.01$ & $21.56 \pm 0.01$ & $0.31 \pm 0.01$ & $0.72 \pm 0.01$ \\
- & 6.60 & 05:05:42.61 & -67:52:44.58 & $20.44 \pm 0.00$ & $20.22 \pm 0.00$ & $19.73 \pm 0.00$ & $0.22 \pm 0.00$ & $0.50 \pm 0.01$ \\
- & 6.61 & 05:05:41.56 & -67:52:47.86 & $20.97 \pm 0.01$ & $20.72 \pm 0.00$ & $20.23 \pm 0.01$ & $0.25 \pm 0.01$ & $0.49 \pm 0.01$ \\
- & 6.92 & 05:05:40.44 & -67:52:38.91 & $23.11 \pm 0.01$ & $22.85 \pm 0.01$ & $22.19 \pm 0.01$ & $0.26 \pm 0.02$ & $0.67 \pm 0.02$ \\
- & 7.38 & 05:05:41.72 & -67:52:48.61 & $20.04 \pm 0.00$ & $19.95 \pm 0.00$ & $19.76 \pm 0.00$ & $0.10 \pm 0.00$ & $0.19 \pm 0.00$ \\
- & 7.70 & 05:05:42.67 & -67:52:36.52 & $21.96 \pm 0.01$ & $21.77 \pm 0.01$ & $21.27 \pm 0.01$ & $0.19 \pm 0.01$ & $0.50 \pm 0.01$ \\
- & 7.92 & 05:05:42.32 & -67:52:34.46 & $21.73 \pm 0.01$ & $21.58 \pm 0.01$ & $21.23 \pm 0.01$ & $0.15 \pm 0.01$ & $0.35 \pm 0.01$ \\
- & 7.97 & 05:05:40.50 & -67:52:36.23 & $23.14 \pm 0.01$ & $22.86 \pm 0.01$ & $22.19 \pm 0.01$ & $0.28 \pm 0.02$ & $0.67 \pm 0.02$ \\
- & 8.05 & 05:05:40.38 & -67:52:37.11 & $22.95 \pm 0.01$ & $22.70 \pm 0.01$ & $22.05 \pm 0.01$ & $0.25 \pm 0.01$ & $0.65 \pm 0.02$ \\
- & 8.11 & 05:05:41.87 & -67:52:49.22 & $22.21 \pm 0.01$ & $21.84 \pm 0.01$ & $20.86 \pm 0.01$ & $0.37 \pm 0.01$ & $0.98 \pm 0.01$ \\
- & 8.38 & 05:05:42.51 & -67:52:47.85 & $21.48 \pm 0.01$ & $21.25 \pm 0.01$ & $20.75 \pm 0.01$ & $0.24 \pm 0.01$ & $0.50 \pm 0.01$ \\
- & 8.78 & 05:05:43.04 & -67:52:38.05 & $22.10 \pm 0.01$ & $21.85 \pm 0.01$ & $21.21 \pm 0.01$ & $0.25 \pm 0.01$ & $0.65 \pm 0.01$ \\
- & 8.79 & 05:05:42.20 & -67:52:33.15 & $22.80 \pm 0.01$ & $22.54 \pm 0.01$ & $21.80 \pm 0.01$ & $0.26 \pm 0.01$ & $0.74 \pm 0.01$ \\
- & 8.79 & 05:05:41.55 & -67:52:32.47 & $21.12 \pm 0.01$ & $20.99 \pm 0.01$ & $20.62 \pm 0.01$ & $0.12 \pm 0.01$ & $0.38 \pm 0.01$ \\
- & 9.01 & 05:05:40.27 & -67:52:46.25 & $22.67 \pm 0.01$ & $22.40 \pm 0.01$ & $21.66 \pm 0.01$ & $0.27 \pm 0.01$ & $0.74 \pm 0.01$ \\
- & 9.12 & 05:05:40.00 & -67:52:40.04 & $20.48 \pm 0.00$ & $20.11 \pm 0.00$ & $19.08 \pm 0.00$ & $0.37 \pm 0.00$ & $1.03 \pm 0.00$ \\
- & 9.14 & 05:05:42.92 & -67:52:35.96 & $22.89 \pm 0.01$ & $22.63 \pm 0.01$ & $21.93 \pm 0.02$ & $0.26 \pm 0.02$ & $0.70 \pm 0.02$ \\
- & 9.18 & 05:05:40.37 & -67:52:47.30 & $19.80 \pm 0.00$ & $19.68 \pm 0.00$ & $19.62 \pm 0.00$ & $0.12 \pm 0.00$ & $0.07 \pm 0.00$ \\
- & 9.20 & 05:05:40.08 & -67:52:44.62 & $22.41 \pm 0.01$ & $22.15 \pm 0.01$ & $21.46 \pm 0.01$ & $0.26 \pm 0.01$ & $0.69 \pm 0.01$ \\
- & 9.32 & 05:05:41.43 & -67:52:31.98 & $22.41 \pm 0.01$ & $22.11 \pm 0.01$ & $21.15 \pm 0.01$ & $0.30 \pm 0.01$ & $0.96 \pm 0.01$ \\
- & 9.44 & 05:05:40.10 & -67:52:45.44 & $21.27 \pm 0.01$ & $21.11 \pm 0.01$ & $20.58 \pm 0.01$ & $0.16 \pm 0.01$ & $0.53 \pm 0.01$ \\
- & 9.53 & 05:05:41.65 & -67:52:31.73 & $21.02 \pm 0.01$ & $20.84 \pm 0.00$ & $20.42 \pm 0.01$ & $0.17 \pm 0.01$ & $0.42 \pm 0.01$ \\
- & 9.84 & 05:05:40.60 & -67:52:49.31 & $22.84 \pm 0.01$ & $22.58 \pm 0.01$ & $21.86 \pm 0.01$ & $0.25 \pm 0.01$ & $0.73 \pm 0.01$ \\
- & 9.94 & 05:05:41.32 & -67:52:51.07 & $23.20 \pm 0.01$ & $22.95 \pm 0.01$ & $22.28 \pm 0.01$ & $0.26 \pm 0.02$ & $0.67 \pm 0.02$ \\
- & 10.03 & 05:05:39.90 & -67:52:44.27 & $22.57 \pm 0.01$ & $22.34 \pm 0.01$ & $21.62 \pm 0.01$ & $0.23 \pm 0.01$ & $0.73 \pm 0.01$ \\
- & 10.12 & 05:05:42.03 & -67:52:51.08 & $23.06 \pm 0.01$ & $22.81 \pm 0.01$ & $22.07 \pm 0.01$ & $0.25 \pm 0.02$ & $0.75 \pm 0.02$ \\
- & 10.23 & 05:05:39.85 & -67:52:43.92 & $22.71 \pm 0.01$ & $22.48 \pm 0.01$ & $21.81 \pm 0.01$ & $0.23 \pm 0.01$ & $0.67 \pm 0.01$ \\
- & 10.28 & 05:05:41.51 & -67:52:31.00 & $22.32 \pm 0.01$ & $22.10 \pm 0.01$ & $21.44 \pm 0.01$ & $0.22 \pm 0.01$ & $0.66 \pm 0.01$ \\
- & 10.31 & 05:05:43.24 & -67:52:36.76 & $20.39 \pm 0.00$ & $20.17 \pm 0.00$ & $19.80 \pm 0.00$ & $0.23 \pm 0.00$ & $0.37 \pm 0.01$ \\
- & 10.32 & 05:05:41.27 & -67:52:51.41 & $19.81 \pm 0.00$ & $19.69 \pm 0.00$ & $19.44 \pm 0.00$ & $0.12 \pm 0.00$ & $0.25 \pm 0.00$ \\
- & 10.33 & 05:05:40.03 & -67:52:35.92 & $21.92 \pm 0.01$ & $21.56 \pm 0.01$ & $20.55 \pm 0.01$ & $0.36 \pm 0.01$ & $1.01 \pm 0.01$ \\
- & 10.41 & 05:05:40.50 & -67:52:49.64 & $22.91 \pm 0.01$ & $22.79 \pm 0.01$ & $22.10 \pm 0.01$ & $0.12 \pm 0.02$ & $0.69 \pm 0.02$ \\
- & 10.45 & 05:05:40.49 & -67:52:49.62 & $22.97 \pm 0.01$ & $22.66 \pm 0.01$ & $21.94 \pm 0.01$ & $0.31 \pm 0.02$ & $0.72 \pm 0.02$ \\
- & 10.51 & 05:05:40.10 & -67:52:47.54 & $23.19 \pm 0.01$ & $22.90 \pm 0.01$ & $22.21 \pm 0.01$ & $0.28 \pm 0.02$ & $0.69 \pm 0.02$ \\
- & 10.76 & 05:05:41.77 & -67:52:30.54 & $19.70 \pm 0.00$ & $19.57 \pm 0.00$ & $19.41 \pm 0.00$ & $0.13 \pm 0.00$ & $0.16 \pm 0.00$ \\
- & 10.89 & 05:05:42.45 & -67:52:51.03 & $21.81 \pm 0.01$ & $21.41 \pm 0.01$ & $20.37 \pm 0.01$ & $0.40 \pm 0.01$ & $1.04 \pm 0.01$ \\
- & 11.00 & 05:05:39.89 & -67:52:46.50 & $22.18 \pm 0.01$ & $21.96 \pm 0.01$ & $21.35 \pm 0.01$ & $0.22 \pm 0.01$ & $0.61 \pm 0.01$ \\
- & 11.18 & 05:05:42.28 & -67:52:30.77 & $22.79 \pm 0.01$ & $22.54 \pm 0.01$ & $21.80 \pm 0.01$ & $0.25 \pm 0.01$ & $0.74 \pm 0.01$ \\
- & 11.30 & 05:05:39.70 & -67:52:37.64 & $23.22 \pm 0.01$ & $22.92 \pm 0.01$ & $22.27 \pm 0.01$ & $0.30 \pm 0.02$ & $0.65 \pm 0.02$ \\
- & 11.40 & 05:05:43.43 & -67:52:45.98 & $22.62 \pm 0.01$ & $22.34 \pm 0.01$ & $21.55 \pm 0.01$ & $0.28 \pm 0.01$ & $0.78 \pm 0.01$ \\
- & 11.49 & 05:05:39.94 & -67:52:47.93 & $19.86 \pm 0.00$ & $19.78 \pm 0.00$ & $19.63 \pm 0.00$ & $0.08 \pm 0.00$ & $0.15 \pm 0.00$ \\
- & 11.61 & 05:05:42.97 & -67:52:32.64 & $21.22 \pm 0.01$ & $21.04 \pm 0.00$ & $20.63 \pm 0.01$ & $0.18 \pm 0.01$ & $0.41 \pm 0.01$ \\
37 & 11.65 & 05:05:42.96 & -67:52:49.98 & $20.11 \pm 0.00$ & $19.68 \pm 0.00$ & $18.71 \pm 0.00$ & $0.42 \pm 0.00$ & $0.97 \pm 0.00$ \\
- & 11.76 & 05:05:39.52 & -67:52:40.34 & $22.65 \pm 0.01$ & $22.41 \pm 0.01$ & $21.69 \pm 0.01$ & $0.24 \pm 0.01$ & $0.72 \pm 0.01$ \\
- & 11.79 & 05:05:41.46 & -67:52:29.49 & $21.88 \pm 0.01$ & $21.68 \pm 0.01$ & $20.94 \pm 0.01$ & $0.20 \pm 0.01$ & $0.74 \pm 0.01$ \\
- & 11.80 & 05:05:42.74 & -67:52:51.15 & $20.59 \pm 0.00$ & $20.37 \pm 0.00$ & $19.91 \pm 0.01$ & $0.23 \pm 0.01$ & $0.46 \pm 0.01$ \\
- & 11.81 & 05:05:40.71 & -67:52:51.95 & $21.67 \pm 0.01$ & $21.57 \pm 0.01$ & $21.17 \pm 0.01$ & $0.10 \pm 0.01$ & $0.40 \pm 0.01$ \\
- & 11.89 & 05:05:43.42 & -67:52:47.17 & $23.05 \pm 0.01$ & $22.77 \pm 0.01$ & $22.11 \pm 0.01$ & $0.28 \pm 0.02$ & $0.66 \pm 0.02$ \\
- & 12.01 & 05:05:40.60 & -67:52:51.86 & $22.63 \pm 0.01$ & $22.39 \pm 0.01$ & $21.83 \pm 0.01$ & $0.23 \pm 0.01$ & $0.57 \pm 0.01$ \\
- & 12.15 & 05:05:42.18 & -67:52:52.95 & $22.46 \pm 0.01$ & $22.24 \pm 0.01$ & $21.66 \pm 0.01$ & $0.22 \pm 0.01$ & $0.59 \pm 0.01$ \\
- & 12.21 & 05:05:42.21 & -67:52:52.98 & $22.13 \pm 0.01$ & $21.76 \pm 0.01$ & $20.77 \pm 0.01$ & $0.36 \pm 0.01$ & $0.99 \pm 0.01$ \\
60 & 12.44 & 05:05:42.24 & -67:52:53.14 & $19.25 \pm 0.00$ & $18.82 \pm 0.00$ & $17.54 \pm 0.00$ & $0.42 \pm 0.00$ & $1.29 \pm 0.00$ \\
- & 12.64 & 05:05:43.51 & -67:52:34.72 & $23.10 \pm 0.01$ & $22.85 \pm 0.01$ & $22.18 \pm 0.01$ & $0.25 \pm 0.02$ & $0.67 \pm 0.02$ \\
- & 12.71 & 05:05:42.72 & -67:52:30.26 & $23.00 \pm 0.01$ & $22.75 \pm 0.01$ & $22.23 \pm 0.01$ & $0.25 \pm 0.01$ & $0.52 \pm 0.02$ \\
- & 12.83 & 05:05:43.17 & -67:52:50.49 & $21.64 \pm 0.01$ & $21.46 \pm 0.01$ & $21.00 \pm 0.01$ & $0.17 \pm 0.01$ & $0.47 \pm 0.01$ \\
A & 12.98 & 05:05:39.56 & -67:52:47.25 & $19.88 \pm 0.00$ & $19.44 \pm 0.00$ & $18.34 \pm 0.00$ & $0.44 \pm 0.00$ & $1.10 \pm 0.00$ \\
- & 13.08 & 05:05:41.82 & -67:52:54.28 & $21.21 \pm 0.01$ & $21.09 \pm 0.00$ & $20.71 \pm 0.01$ & $0.11 \pm 0.01$ & $0.39 \pm 0.01$ \\
- & 13.14 & 05:05:39.75 & -67:52:33.26 & $21.71 \pm 0.01$ & $21.53 \pm 0.01$ & $20.96 \pm 0.01$ & $0.19 \pm 0.01$ & $0.57 \pm 0.01$ \\
- & 13.21 & 05:05:43.61 & -67:52:47.95 & $22.21 \pm 0.01$ & $21.95 \pm 0.01$ & $21.34 \pm 0.01$ & $0.26 \pm 0.01$ & $0.60 \pm 0.01$ \\
- & 13.25 & 05:05:42.37 & -67:52:53.77 & $22.43 \pm 0.01$ & $22.19 \pm 0.01$ & $21.51 \pm 0.01$ & $0.24 \pm 0.01$ & $0.68 \pm 0.01$ \\
- & 13.76 & 05:05:41.05 & -67:52:54.66 & $22.72 \pm 0.01$ & $22.46 \pm 0.01$ & $21.84 \pm 0.01$ & $0.26 \pm 0.01$ & $0.63 \pm 0.01$ \\
- & 13.86 & 05:05:39.15 & -67:52:42.11 & $22.81 \pm 0.01$ & $22.55 \pm 0.01$ & $21.83 \pm 0.01$ & $0.26 \pm 0.01$ & $0.72 \pm 0.01$ \\
- & 13.96 & 05:05:44.05 & -67:52:42.95 & $22.45 \pm 0.01$ & $22.14 \pm 0.01$ & $21.37 \pm 0.01$ & $0.31 \pm 0.01$ & $0.77 \pm 0.01$ \\
- & 13.96 & 05:05:44.04 & -67:52:43.20 & $21.83 \pm 0.01$ & $21.39 \pm 0.01$ & $20.32 \pm 0.01$ & $0.43 \pm 0.01$ & $1.07 \pm 0.01$ \\
- & 14.03 & 05:05:40.45 & -67:52:53.72 & $23.12 \pm 0.01$ & $22.81 \pm 0.01$ & $22.05 \pm 0.01$ & $0.31 \pm 0.02$ & $0.76 \pm 0.02$ \\
- & 14.04 & 05:05:41.85 & -67:52:27.29 & $21.12 \pm 0.01$ & $20.89 \pm 0.00$ & $20.21 \pm 0.01$ & $0.23 \pm 0.01$ & $0.67 \pm 0.01$ \\
- & 14.12 & 05:05:41.53 & -67:52:27.14 & $21.09 \pm 0.01$ & $20.94 \pm 0.00$ & $20.45 \pm 0.01$ & $0.15 \pm 0.01$ & $0.49 \pm 0.01$ \\
- & 14.13 & 05:05:41.28 & -67:52:27.25 & $22.57 \pm 0.01$ & $22.34 \pm 0.01$ & $21.77 \pm 0.01$ & $0.23 \pm 0.01$ & $0.58 \pm 0.01$ \\
- & 14.24 & 05:05:39.49 & -67:52:33.40 & $21.93 \pm 0.01$ & $21.54 \pm 0.01$ & $20.54 \pm 0.01$ & $0.39 \pm 0.01$ & $1.00 \pm 0.01$ \\
- & 14.26 & 05:05:41.50 & -67:52:27.00 & $20.30 \pm 0.00$ & $20.09 \pm 0.00$ & $19.76 \pm 0.00$ & $0.21 \pm 0.00$ & $0.33 \pm 0.01$ \\
- & 14.28 & 05:05:44.10 & -67:52:43.11 & $21.42 \pm 0.01$ & $21.27 \pm 0.01$ & $20.94 \pm 0.01$ & $0.15 \pm 0.01$ & $0.33 \pm 0.01$ \\
- & 14.29 & 05:05:43.01 & -67:52:53.10 & $23.13 \pm 0.01$ & $22.80 \pm 0.01$ & $22.04 \pm 0.01$ & $0.33 \pm 0.02$ & $0.76 \pm 0.02$ \\
- & 14.35 & 05:05:40.05 & -67:52:52.66 & $22.74 \pm 0.01$ & $22.49 \pm 0.01$ & $21.88 \pm 0.01$ & $0.25 \pm 0.01$ & $0.61 \pm 0.01$ \\
80 & 14.47 & 05:05:43.32 & -67:52:30.53 & $19.69 \pm 0.00$ & $19.25 \pm 0.00$ & $18.19 \pm 0.00$ & $0.44 \pm 0.00$ & $1.06 \pm 0.00$ \\
- & 14.54 & 05:05:41.86 & -67:52:55.72 & $23.05 \pm 0.01$ & $22.76 \pm 0.01$ & $22.06 \pm 0.01$ & $0.29 \pm 0.02$ & $0.70 \pm 0.02$ \\
- & 14.56 & 05:05:40.83 & -67:52:55.15 & $22.77 \pm 0.01$ & $22.52 \pm 0.01$ & $21.80 \pm 0.01$ & $0.24 \pm 0.01$ & $0.72 \pm 0.01$ \\
- & 14.56 & 05:05:44.10 & -67:52:44.85 & $22.54 \pm 0.01$ & $22.21 \pm 0.01$ & $21.53 \pm 0.01$ & $0.33 \pm 0.01$ & $0.68 \pm 0.01$ \\
- & 14.66 & 05:05:39.51 & -67:52:32.59 & $22.17 \pm 0.01$ & $21.97 \pm 0.01$ & $21.45 \pm 0.01$ & $0.20 \pm 0.01$ & $0.53 \pm 0.01$ \\
- & 14.77 & 05:05:39.20 & -67:52:47.16 & $20.77 \pm 0.00$ & $20.70 \pm 0.00$ & $20.50 \pm 0.01$ & $0.08 \pm 0.01$ & $0.20 \pm 0.01$ \\
- & 14.82 & 05:05:44.20 & -67:52:39.36 & $22.00 \pm 0.01$ & $21.77 \pm 0.01$ & $21.34 \pm 0.01$ & $0.24 \pm 0.01$ & $0.42 \pm 0.01$ \\
- & 14.96 & 05:05:38.97 & -67:52:43.06 & $21.90 \pm 0.01$ & $21.70 \pm 0.01$ & $21.14 \pm 0.01$ & $0.20 \pm 0.01$ & $0.56 \pm 0.01$ \\
- & 15.04 & 05:05:39.32 & -67:52:49.01 & $21.75 \pm 0.01$ & $21.48 \pm 0.01$ & $20.90 \pm 0.01$ & $0.27 \pm 0.01$ & $0.58 \pm 0.01$ \\
- & 15.06 & 05:05:39.33 & -67:52:33.32 & $23.19 \pm 0.01$ & $22.91 \pm 0.01$ & $22.19 \pm 0.01$ & $0.28 \pm 0.02$ & $0.72 \pm 0.02$ \\
- & 15.07 & 05:05:43.86 & -67:52:33.28 & $21.31 \pm 0.01$ & $21.12 \pm 0.00$ & $20.78 \pm 0.01$ & $0.18 \pm 0.01$ & $0.35 \pm 0.01$ \\
- & 15.16 & 05:05:38.92 & -67:52:40.44 & $21.22 \pm 0.01$ & $21.10 \pm 0.00$ & $20.90 \pm 0.01$ & $0.12 \pm 0.01$ & $0.20 \pm 0.01$ \\
- & 15.17 & 05:05:42.23 & -67:52:26.51 & $21.44 \pm 0.01$ & $21.31 \pm 0.01$ & $20.82 \pm 0.01$ & $0.13 \pm 0.01$ & $0.48 \pm 0.01$ \\
- & 15.23 & 05:05:39.28 & -67:52:49.02 & $21.00 \pm 0.00$ & $20.76 \pm 0.00$ & $20.16 \pm 0.01$ & $0.24 \pm 0.01$ & $0.60 \pm 0.01$ \\
- & 15.29 & 05:05:39.30 & -67:52:33.18 & $23.15 \pm 0.01$ & $22.88 \pm 0.01$ & $22.11 \pm 0.01$ & $0.27 \pm 0.02$ & $0.77 \pm 0.02$ \\
- & 15.57 & 05:05:42.48 & -67:52:26.51 & $22.79 \pm 0.01$ & $22.52 \pm 0.01$ & $21.72 \pm 0.01$ & $0.26 \pm 0.01$ & $0.81 \pm 0.01$ \\
- & 15.65 & 05:05:41.81 & -67:52:25.65 & $22.23 \pm 0.01$ & $22.00 \pm 0.01$ & $21.28 \pm 0.01$ & $0.23 \pm 0.01$ & $0.72 \pm 0.01$ \\
- & 15.81 & 05:05:40.92 & -67:52:25.93 & $22.92 \pm 0.01$ & $22.67 \pm 0.01$ & $21.96 \pm 0.01$ & $0.25 \pm 0.01$ & $0.71 \pm 0.01$ \\
- & 15.81 & 05:05:44.37 & -67:52:39.22 & $22.50 \pm 0.01$ & $22.29 \pm 0.01$ & $21.72 \pm 0.01$ & $0.20 \pm 0.01$ & $0.57 \pm 0.01$ \\
- & 15.86 & 05:05:39.28 & -67:52:50.18 & $23.08 \pm 0.01$ & $22.84 \pm 0.01$ & $22.18 \pm 0.01$ & $0.25 \pm 0.02$ & $0.65 \pm 0.02$ \\
- & 16.04 & 05:05:42.30 & -67:52:25.72 & $22.08 \pm 0.01$ & $21.88 \pm 0.01$ & $21.45 \pm 0.01$ & $0.20 \pm 0.01$ & $0.43 \pm 0.01$ \\
- & 16.06 & 05:05:38.97 & -67:52:35.18 & $22.77 \pm 0.01$ & $22.52 \pm 0.01$ & $21.88 \pm 0.01$ & $0.25 \pm 0.01$ & $0.64 \pm 0.01$ \\
- & 16.15 & 05:05:44.45 & -67:52:42.42 & $22.28 \pm 0.01$ & $22.02 \pm 0.01$ & $21.39 \pm 0.01$ & $0.26 \pm 0.01$ & $0.63 \pm 0.01$ \\
- & 16.16 & 05:05:43.43 & -67:52:28.84 & $23.29 \pm 0.01$ & $22.98 \pm 0.01$ & $22.27 \pm 0.01$ & $0.31 \pm 0.02$ & $0.71 \pm 0.02$ \\
- & 16.48 & 05:05:38.88 & -67:52:47.24 & $19.66 \pm 0.00$ & $19.65 \pm 0.00$ & $19.66 \pm 0.00$ & $0.01 \pm 0.00$ & $-0.01 \pm 0.00$ \\
- & 16.54 & 05:05:43.47 & -67:52:28.56 & $23.02 \pm 0.01$ & $22.78 \pm 0.01$ & $22.09 \pm 0.01$ & $0.23 \pm 0.01$ & $0.69 \pm 0.02$ \\
- & 16.55 & 05:05:39.90 & -67:52:54.76 & $22.56 \pm 0.01$ & $22.27 \pm 0.01$ & $21.51 \pm 0.01$ & $0.29 \pm 0.01$ & $0.76 \pm 0.01$ \\
- & 16.59 & 05:05:43.76 & -67:52:30.04 & $22.56 \pm 0.01$ & $22.31 \pm 0.01$ & $21.65 \pm 0.01$ & $0.25 \pm 0.01$ & $0.66 \pm 0.01$ \\
- & 16.66 & 05:05:40.07 & -67:52:26.99 & $22.88 \pm 0.01$ & $22.64 \pm 0.01$ & $22.00 \pm 0.01$ & $0.24 \pm 0.01$ & $0.64 \pm 0.01$ \\
- & 16.80 & 05:05:40.66 & -67:52:57.20 & $22.41 \pm 0.01$ & $22.21 \pm 0.01$ & $21.64 \pm 0.01$ & $0.20 \pm 0.01$ & $0.56 \pm 0.01$ \\
- & 16.95 & 05:05:44.21 & -67:52:32.92 & $21.66 \pm 0.01$ & $21.47 \pm 0.01$ & $21.06 \pm 0.01$ & $0.19 \pm 0.01$ & $0.41 \pm 0.01$ \\
- & 17.09 & 05:05:39.99 & -67:52:55.73 & $20.52 \pm 0.00$ & $20.06 \pm 0.00$ & $18.97 \pm 0.00$ & $0.46 \pm 0.01$ & $1.09 \pm 0.00$ \\
- & 17.53 & 05:05:44.09 & -67:52:51.68 & $22.41 \pm 0.01$ & $22.19 \pm 0.01$ & $21.60 \pm 0.01$ & $0.22 \pm 0.01$ & $0.59 \pm 0.01$ \\
- & 17.58 & 05:05:41.27 & -67:52:23.77 & $21.74 \pm 0.01$ & $21.63 \pm 0.01$ & $21.21 \pm 0.01$ & $0.12 \pm 0.01$ & $0.42 \pm 0.01$ \\
- & 17.73 & 05:05:42.94 & -67:52:57.28 & $21.06 \pm 0.01$ & $20.98 \pm 0.01$ & $20.75 \pm 0.01$ & $0.08 \pm 0.01$ & $0.22 \pm 0.01$ \\
- & 17.74 & 05:05:39.06 & -67:52:51.67 & $22.42 \pm 0.01$ & $22.14 \pm 0.01$ & $21.40 \pm 0.01$ & $0.28 \pm 0.01$ & $0.74 \pm 0.01$ \\
- & 17.74 & 05:05:38.46 & -67:52:42.20 & $22.67 \pm 0.01$ & $22.38 \pm 0.01$ & $21.57 \pm 0.01$ & $0.30 \pm 0.01$ & $0.81 \pm 0.01$ \\
- & 17.75 & 05:05:38.86 & -67:52:32.56 & $22.09 \pm 0.01$ & $21.88 \pm 0.01$ & $21.25 \pm 0.01$ & $0.21 \pm 0.01$ & $0.63 \pm 0.01$ \\
- & 17.77 & 05:05:39.44 & -67:52:28.32 & $22.62 \pm 0.01$ & $22.35 \pm 0.01$ & $21.66 \pm 0.01$ & $0.27 \pm 0.01$ & $0.69 \pm 0.01$ \\
- & 17.84 & 05:05:39.24 & -67:52:53.17 & $23.14 \pm 0.01$ & $22.83 \pm 0.01$ & $22.13 \pm 0.01$ & $0.31 \pm 0.02$ & $0.70 \pm 0.02$ \\
- & 18.12 & 05:05:43.76 & -67:52:54.63 & $22.77 \pm 0.01$ & $22.52 \pm 0.01$ & $21.91 \pm 0.01$ & $0.25 \pm 0.02$ & $0.61 \pm 0.02$ \\
- & 18.25 & 05:05:44.47 & -67:52:49.66 & $21.71 \pm 0.01$ & $21.54 \pm 0.01$ & $20.93 \pm 0.01$ & $0.17 \pm 0.01$ & $0.61 \pm 0.01$ \\
- & 18.28 & 05:05:44.55 & -67:52:48.74 & $21.22 \pm 0.01$ & $21.12 \pm 0.00$ & $20.89 \pm 0.01$ & $0.10 \pm 0.01$ & $0.23 \pm 0.01$ \\
- & 18.43 & 05:05:41.19 & -67:52:59.54 & $22.98 \pm 0.01$ & $22.73 \pm 0.01$ & $21.97 \pm 0.01$ & $0.26 \pm 0.01$ & $0.75 \pm 0.01$ \\
- & 18.60 & 05:05:39.36 & -67:52:27.63 & $22.57 \pm 0.01$ & $22.40 \pm 0.01$ & $21.83 \pm 0.01$ & $0.17 \pm 0.01$ & $0.57 \pm 0.01$ \\
- & 18.67 & 05:05:38.46 & -67:52:47.14 & $22.24 \pm 0.01$ & $21.96 \pm 0.01$ & $21.20 \pm 0.01$ & $0.28 \pm 0.01$ & $0.76 \pm 0.01$ \\
- & 18.72 & 05:05:44.78 & -67:52:46.46 & $22.69 \pm 0.01$ & $22.42 \pm 0.01$ & $21.70 \pm 0.01$ & $0.27 \pm 0.02$ & $0.72 \pm 0.02$ \\
- & 18.78 & 05:05:43.74 & -67:52:26.89 & $22.15 \pm 0.01$ & $21.92 \pm 0.01$ & $21.25 \pm 0.01$ & $0.23 \pm 0.01$ & $0.67 \pm 0.01$ \\
- & 18.87 & 05:05:41.54 & -67:53:00.13 & $20.56 \pm 0.00$ & $20.44 \pm 0.00$ & $20.25 \pm 0.01$ & $0.12 \pm 0.01$ & $0.19 \pm 0.01$ \\
- & 18.96 & 05:05:39.04 & -67:52:53.53 & $20.56 \pm 0.00$ & $20.41 \pm 0.00$ & $20.01 \pm 0.01$ & $0.14 \pm 0.01$ & $0.40 \pm 0.01$ \\
- & 19.02 & 05:05:40.29 & -67:52:58.80 & $22.91 \pm 0.01$ & $22.66 \pm 0.01$ & $22.03 \pm 0.01$ & $0.26 \pm 0.01$ & $0.63 \pm 0.01$ \\
- & 19.15 & 05:05:39.64 & -67:52:25.63 & $18.76 \pm 0.00$ & $18.14 \pm 0.00$ & $16.72 \pm 0.00$ & $0.62 \pm 0.00$ & $1.42 \pm 0.00$ \\
- & 19.27 & 05:05:43.22 & -67:52:58.21 & $21.06 \pm 0.01$ & $20.87 \pm 0.01$ & $20.39 \pm 0.01$ & $0.19 \pm 0.01$ & $0.48 \pm 0.01$ \\
- & 19.33 & 05:05:38.31 & -67:52:46.55 & $21.95 \pm 0.01$ & $21.66 \pm 0.01$ & $20.95 \pm 0.01$ & $0.29 \pm 0.01$ & $0.71 \pm 0.01$ \\
- & 19.34 & 05:05:38.44 & -67:52:33.80 & $19.23 \pm 0.00$ & $18.78 \pm 0.00$ & $17.71 \pm 0.00$ & $0.46 \pm 0.00$ & $1.06 \pm 0.00$ \\
- & 19.44 & 05:05:43.94 & -67:52:55.50 & $22.70 \pm 0.01$ & $22.45 \pm 0.01$ & $21.76 \pm 0.01$ & $0.25 \pm 0.01$ & $0.70 \pm 0.01$ \\
- & 19.56 & 05:05:38.15 & -67:52:43.40 & $19.61 \pm 0.00$ & $19.28 \pm 0.00$ & $18.33 \pm 0.00$ & $0.33 \pm 0.00$ & $0.95 \pm 0.00$ \\
- & 19.59 & 05:05:40.00 & -67:52:58.66 & $21.87 \pm 0.01$ & $21.62 \pm 0.01$ & $20.99 \pm 0.01$ & $0.26 \pm 0.01$ & $0.62 \pm 0.01$ \\
- & 19.78 & 05:05:38.10 & -67:52:42.66 & $23.04 \pm 0.01$ & $22.79 \pm 0.01$ & $22.09 \pm 0.01$ & $0.24 \pm 0.02$ & $0.70 \pm 0.02$ \\
- & 19.79 & 05:05:44.75 & -67:52:32.60 & $21.75 \pm 0.01$ & $21.35 \pm 0.01$ & $20.33 \pm 0.01$ & $0.40 \pm 0.01$ & $1.02 \pm 0.01$ \\
- & 19.82 & 05:05:45.10 & -67:52:42.30 & $21.61 \pm 0.01$ & $21.35 \pm 0.01$ & $20.69 \pm 0.01$ & $0.26 \pm 0.01$ & $0.67 \pm 0.01$ \\
- & 19.94 & 05:05:44.78 & -67:52:49.85 & $17.98 \pm 0.00$ & $18.04 \pm 0.00$ & $18.02 \pm 0.00$ & $-0.06 \pm 0.00$ & $0.02 \pm 0.00$ \\
- & 19.95 & 05:05:45.12 & -67:52:42.28 & $21.78 \pm 0.01$ & $21.59 \pm 0.01$ & $20.99 \pm 0.01$ & $0.18 \pm 0.01$ & $0.61 \pm 0.01$ \\
- & 19.98 & 05:05:44.81 & -67:52:49.65 & $22.08 \pm 0.01$ & $21.94 \pm 0.01$ & $21.41 \pm 0.01$ & $0.14 \pm 0.01$ & $0.53 \pm 0.01$ \\
- & 20.01 & 05:05:41.84 & -67:53:01.23 & $22.19 \pm 0.01$ & $21.91 \pm 0.01$ & $21.34 \pm 0.01$ & $0.28 \pm 0.01$ & $0.57 \pm 0.01$ \\
- & 20.06 & 05:05:40.86 & -67:52:21.63 & $22.37 \pm 0.01$ & $22.13 \pm 0.01$ & $21.48 \pm 0.01$ & $0.24 \pm 0.01$ & $0.65 \pm 0.01$ \\
- & 20.41 & 05:05:45.18 & -67:52:38.71 & $19.70 \pm 0.00$ & $19.18 \pm 0.00$ & $18.10 \pm 0.00$ & $0.52 \pm 0.00$ & $1.07 \pm 0.00$ \\
- & 20.46 & 05:05:38.06 & -67:52:36.92 & $21.01 \pm 0.00$ & $20.87 \pm 0.00$ & $20.55 \pm 0.01$ & $0.14 \pm 0.01$ & $0.32 \pm 0.01$ \\
- & 20.47 & 05:05:44.05 & -67:52:56.33 & $21.16 \pm 0.01$ & $20.99 \pm 0.00$ & $20.65 \pm 0.01$ & $0.16 \pm 0.01$ & $0.34 \pm 0.01$ \\
- & 20.54 & 05:05:37.97 & -67:52:39.66 & $22.30 \pm 0.01$ & $22.09 \pm 0.01$ & $21.51 \pm 0.01$ & $0.21 \pm 0.01$ & $0.58 \pm 0.01$ \\
- & 20.58 & 05:05:37.95 & -67:52:40.99 & $22.09 \pm 0.01$ & $21.89 \pm 0.01$ & $21.38 \pm 0.01$ & $0.20 \pm 0.01$ & $0.51 \pm 0.01$ \\
- & 20.66 & 05:05:44.96 & -67:52:49.39 & $20.64 \pm 0.00$ & $20.23 \pm 0.00$ & $19.13 \pm 0.00$ & $0.42 \pm 0.01$ & $1.10 \pm 0.00$ \\
- & 20.68 & 05:05:42.22 & -67:53:01.64 & $22.77 \pm 0.01$ & $22.56 \pm 0.01$ & $21.94 \pm 0.01$ & $0.21 \pm 0.01$ & $0.62 \pm 0.01$ \\
- & 20.73 & 05:05:42.93 & -67:53:00.58 & $21.49 \pm 0.01$ & $21.35 \pm 0.01$ & $20.92 \pm 0.01$ & $0.14 \pm 0.01$ & $0.43 \pm 0.01$ \\
- & 20.74 & 05:05:45.08 & -67:52:47.85 & $20.66 \pm 0.01$ & $20.40 \pm 0.00$ & $19.92 \pm 0.01$ & $0.26 \pm 0.01$ & $0.49 \pm 0.01$ \\
- & 20.92 & 05:05:43.56 & -67:52:23.52 & $22.32 \pm 0.01$ & $22.10 \pm 0.01$ & $21.43 \pm 0.01$ & $0.22 \pm 0.01$ & $0.67 \pm 0.01$ \\
- & 20.93 & 05:05:41.78 & -67:52:20.35 & $22.40 \pm 0.01$ & $22.19 \pm 0.01$ & $21.62 \pm 0.01$ & $0.22 \pm 0.01$ & $0.56 \pm 0.01$ \\
- & 21.06 & 05:05:38.13 & -67:52:48.97 & $20.61 \pm 0.00$ & $20.32 \pm 0.00$ & $19.62 \pm 0.00$ & $0.29 \pm 0.01$ & $0.69 \pm 0.01$ \\
- & 21.14 & 05:05:37.86 & -67:52:42.10 & $19.41 \pm 0.00$ & $19.13 \pm 0.00$ & $18.20 \pm 0.00$ & $0.28 \pm 0.00$ & $0.92 \pm 0.00$ \\
- & 21.23 & 05:05:37.84 & -67:52:42.37 & $20.61 \pm 0.00$ & $20.44 \pm 0.00$ & $20.11 \pm 0.01$ & $0.17 \pm 0.01$ & $0.33 \pm 0.01$ \\
- & 21.24 & 05:05:43.84 & -67:52:58.30 & $23.01 \pm 0.01$ & $22.77 \pm 0.01$ & $22.08 \pm 0.01$ & $0.24 \pm 0.01$ & $0.69 \pm 0.02$ \\
- & 21.29 & 05:05:41.31 & -67:53:02.49 & $22.80 \pm 0.01$ & $22.55 \pm 0.01$ & $21.76 \pm 0.01$ & $0.25 \pm 0.02$ & $0.80 \pm 0.02$ \\
- & 21.32 & 05:05:44.34 & -67:52:26.59 & $21.60 \pm 0.01$ & $21.25 \pm 0.01$ & $20.30 \pm 0.01$ & $0.35 \pm 0.01$ & $0.94 \pm 0.01$ \\
- & 21.35 & 05:05:42.72 & -67:52:20.86 & $22.72 \pm 0.01$ & $22.50 \pm 0.01$ & $21.94 \pm 0.01$ & $0.22 \pm 0.01$ & $0.56 \pm 0.01$ \\
- & 21.36 & 05:05:38.55 & -67:52:53.95 & $22.43 \pm 0.01$ & $22.22 \pm 0.01$ & $21.65 \pm 0.01$ & $0.21 \pm 0.01$ & $0.57 \pm 0.01$ \\
- & 21.39 & 05:05:43.84 & -67:52:24.01 & $20.66 \pm 0.00$ & $20.41 \pm 0.00$ & $20.06 \pm 0.01$ & $0.25 \pm 0.01$ & $0.35 \pm 0.01$ \\
- & 21.40 & 05:05:41.02 & -67:53:02.41 & $22.45 \pm 0.01$ & $22.07 \pm 0.01$ & $21.10 \pm 0.01$ & $0.38 \pm 0.01$ & $0.97 \pm 0.01$ \\
- & 21.41 & 05:05:43.63 & -67:52:59.33 & $22.45 \pm 0.01$ & $22.26 \pm 0.01$ & $21.66 \pm 0.01$ & $0.19 \pm 0.01$ & $0.59 \pm 0.01$ \\
- & 21.43 & 05:05:45.38 & -67:52:42.55 & $21.60 \pm 0.01$ & $21.45 \pm 0.01$ & $21.01 \pm 0.01$ & $0.15 \pm 0.01$ & $0.44 \pm 0.01$ \\
- & 21.54 & 05:05:41.88 & -67:52:19.78 & $19.84 \pm 0.00$ & $19.44 \pm 0.00$ & $18.32 \pm 0.00$ & $0.39 \pm 0.00$ & $1.12 \pm 0.00$ \\
- & 21.56 & 05:05:43.82 & -67:52:58.80 & $23.16 \pm 0.01$ & $22.91 \pm 0.01$ & $22.13 \pm 0.01$ & $0.25 \pm 0.02$ & $0.78 \pm 0.02$ \\
- & 21.57 & 05:05:44.71 & -67:52:28.78 & $22.91 \pm 0.01$ & $22.57 \pm 0.01$ & $21.81 \pm 0.01$ & $0.34 \pm 0.02$ & $0.77 \pm 0.02$ \\
- & 21.63 & 05:05:44.34 & -67:52:56.38 & $22.53 \pm 0.01$ & $22.31 \pm 0.01$ & $21.62 \pm 0.01$ & $0.23 \pm 0.01$ & $0.69 \pm 0.02$ \\
- & 21.64 & 05:05:38.93 & -67:52:56.80 & $22.81 \pm 0.01$ & $22.57 \pm 0.01$ & $21.92 \pm 0.01$ & $0.24 \pm 0.01$ & $0.66 \pm 0.01$ \\
- & 21.72 & 05:05:44.62 & -67:52:27.86 & $21.48 \pm 0.01$ & $21.32 \pm 0.01$ & $20.92 \pm 0.01$ & $0.16 \pm 0.01$ & $0.39 \pm 0.01$ \\
- & 21.81 & 05:05:42.90 & -67:53:01.78 & $23.06 \pm 0.01$ & $22.77 \pm 0.01$ & $21.79 \pm 0.01$ & $0.29 \pm 0.01$ & $0.97 \pm 0.01$ \\
- & 21.91 & 05:05:38.64 & -67:52:55.40 & $22.36 \pm 0.01$ & $22.10 \pm 0.01$ & $21.43 \pm 0.01$ & $0.26 \pm 0.01$ & $0.67 \pm 0.01$ \\
- & 21.91 & 05:05:43.94 & -67:52:23.80 & $21.17 \pm 0.01$ & $21.07 \pm 0.01$ & $20.71 \pm 0.01$ & $0.10 \pm 0.01$ & $0.37 \pm 0.01$ \\
- & 21.94 & 05:05:38.03 & -67:52:49.97 & $23.18 \pm 0.01$ & $22.89 \pm 0.01$ & $22.10 \pm 0.01$ & $0.30 \pm 0.02$ & $0.78 \pm 0.02$ \\
- & 22.00 & 05:05:43.38 & -67:52:21.70 & $18.88 \pm 0.00$ & $18.31 \pm 0.00$ & $17.08 \pm 0.00$ & $0.57 \pm 0.00$ & $1.23 \pm 0.00$ \\
- & 22.08 & 05:05:42.18 & -67:53:03.09 & $22.25 \pm 0.01$ & $22.04 \pm 0.01$ & $21.48 \pm 0.01$ & $0.20 \pm 0.01$ & $0.57 \pm 0.01$ \\
- & 22.12 & 05:05:40.34 & -67:52:20.30 & $23.23 \pm 0.01$ & $22.96 \pm 0.01$ & $22.13 \pm 0.01$ & $0.27 \pm 0.02$ & $0.82 \pm 0.02$ \\
- & 22.17 & 05:05:43.97 & -67:52:58.90 & $20.89 \pm 0.00$ & $20.79 \pm 0.00$ & $20.41 \pm 0.01$ & $0.10 \pm 0.01$ & $0.38 \pm 0.01$ \\
- & 22.25 & 05:05:39.16 & -67:52:23.78 & $22.67 \pm 0.01$ & $22.41 \pm 0.01$ & $21.70 \pm 0.01$ & $0.26 \pm 0.01$ & $0.71 \pm 0.01$ \\
- & 22.32 & 05:05:37.78 & -67:52:47.08 & $22.18 \pm 0.01$ & $21.84 \pm 0.01$ & $20.94 \pm 0.01$ & $0.34 \pm 0.01$ & $0.90 \pm 0.01$ \\
- & 22.33 & 05:05:42.36 & -67:52:19.36 & $21.77 \pm 0.01$ & $21.55 \pm 0.01$ & $20.99 \pm 0.01$ & $0.22 \pm 0.01$ & $0.55 \pm 0.01$ \\
- & 22.33 & 05:05:37.84 & -67:52:34.39 & $22.24 \pm 0.01$ & $22.03 \pm 0.01$ & $21.46 \pm 0.01$ & $0.21 \pm 0.01$ & $0.57 \pm 0.01$ \\
- & 22.39 & 05:05:45.52 & -67:52:44.48 & $18.36 \pm 0.00$ & $18.26 \pm 0.00$ & $18.28 \pm 0.00$ & $0.10 \pm 0.00$ & $-0.02 \pm 0.00$ \\
- & 22.55 & 05:05:39.12 & -67:52:23.56 & $20.03 \pm 0.00$ & $19.67 \pm 0.00$ & $18.59 \pm 0.00$ & $0.36 \pm 0.00$ & $1.08 \pm 0.00$ \\
- & 22.58 & 05:05:44.02 & -67:52:59.24 & $21.04 \pm 0.01$ & $20.82 \pm 0.00$ & $20.30 \pm 0.01$ & $0.21 \pm 0.01$ & $0.52 \pm 0.01$ \\
- & 22.58 & 05:05:45.16 & -67:52:51.54 & $19.83 \pm 0.00$ & $19.66 \pm 0.00$ & $19.29 \pm 0.00$ & $0.17 \pm 0.00$ & $0.36 \pm 0.00$ \\
- & 22.61 & 05:05:41.88 & -67:52:18.71 & $21.05 \pm 0.00$ & $20.91 \pm 0.00$ & $20.52 \pm 0.01$ & $0.14 \pm 0.01$ & $0.40 \pm 0.01$ \\
- & 22.63 & 05:05:38.27 & -67:52:28.69 & $23.01 \pm 0.01$ & $22.70 \pm 0.01$ & $21.99 \pm 0.01$ & $0.31 \pm 0.02$ & $0.71 \pm 0.02$ \\
- & 22.63 & 05:05:39.99 & -67:52:20.53 & $21.77 \pm 0.01$ & $21.62 \pm 0.01$ & $21.18 \pm 0.01$ & $0.14 \pm 0.01$ & $0.45 \pm 0.01$ \\
- & 22.65 & 05:05:37.94 & -67:52:50.58 & $23.23 \pm 0.01$ & $22.97 \pm 0.01$ & $22.26 \pm 0.01$ & $0.26 \pm 0.02$ & $0.70 \pm 0.02$ 
\enddata
\label{table:photometrydeml71}
\end{deluxetable*}

\acknowledgments
This research is supported by the NSTC grant 114-2112-M-004-001-MY2 from the National Science and Technology Council of Taiwan. KCP is supported by the NSTC through grant NSTC 115-2112-M-007-003.

Machine learning tools were used to suggest language improvements within the manuscript.

We acknowledge the use of NASA’s Astrophysics Data System Bibliographic Services and the SIMBAD database, operated at CDS, Strasbourg, France \citep{Wenger2000}.

This research is based on observations made with the NASA/ESA Hubble Space Telescope obtained from the Space Telescope Science Institute, which is operated by the Association of Universities for Research in Astronomy, Inc., under NASA contract NAS 5--26555. These observations are associated with program 13282.

Some of the data presented in this article were obtained from the Mikulski Archive for Space Telescopes (MAST) at the Space Telescope Science Institute. The specific observations analyzed can be accessed via \dataset[doi:10.17909/13bn-an02]{https://doi.org/10.17909/13bn-an02}.

This work has made use of data from the European Space Agency (ESA) mission
{\it Gaia} (\url{https://www.cosmos.esa.int/gaia}), processed by the {\it Gaia}
Data Processing and Analysis Consortium (DPAC,
\url{https://www.cosmos.esa.int/web/gaia/dpac/consortium}). Funding for the DPAC
has been provided by national institutions, in particular the institutions
participating in the {\it Gaia} Multilateral Agreement.

\emph{Software:} SAOImage DS9 \citep{Joye2003}, astropy \citep{Astropy2018}, matplotlib \citep{Hunter2007}, numpy \citep{vanderWalt2011, Harris2020}, scipy \citep{Virtanen2020}, scikit-learn \citep{Pedregosa2011}


\end{CJK}

\newpage

\bibliographystyle{apj}
\bibliography{cjli}
\end{document}